\documentclass[twocolumn,10pt]{article}

\usepackage[utf8]{inputenc}
\usepackage[T1]{fontenc}
\usepackage{amsmath,amssymb,amsthm}
\usepackage{booktabs}\usepackage{tabularx}
\usepackage{graphicx}
\usepackage[margin=0.75in,columnsep=0.22in]{geometry}
\usepackage[numbers,sort&compress]{natbib}
\usepackage{url}
\usepackage[colorlinks=true,linkcolor=blue,citecolor=blue,urlcolor=blue]{hyperref}
\usepackage{microtype}
\usepackage{fvextra}

\newcommand{\ql}{QuantLib}
\newcommand{\pr}[1]{PR~\##1}
\newcommand{\ArtifactURL}{\url{https://github.com/runchee/proof-companion}}
\newcommand{\artifactdoi}{\href{https://doi.org/10.5281/zenodo.24670935}{\mbox{10.5281/zenodo.24670935}}}

\newcommand{\titlefntext}[2]{%
  \begingroup
  \renewcommand{\thefootnote}{#1}%
  \footnotetext[0]{#2}%
  \endgroup
}

\begin{document}

\twocolumn[{%
\begin{center}
{\LARGE\bfseries Machine-Checked Proof Companions for a Quant Library:\\[4pt]
What Derived Limits Disclose, and What They Cost\par}
\vspace{1.0em}
{\large Yang Ye\textsuperscript{*}\par}
\vspace{0.35em}
{\small v0.3 (December 5, 2026)\textsuperscript{\dag}\par}
\vspace{1.4em}
\end{center}
}]
\titlefntext{*}{Runchee Technology. Email: \href{mailto:yy@runchee.com}{\texttt{yy@runchee.com}}.\\
ORCID: \href{https://orcid.org/0000-0003-3431-6276}{\mbox{0000-0003-3431-6276}}.}
\titlefntext{\dag}{Prior versions: v0.1 (November 25, 2026) and v0.2 (December 3, 2026).}

\begin{abstract}
When a quantitative-finance library changes a pricing engine, what
guarantees the change meets its claimed value? We report on a practice in
which an engine change ships with a \emph{proof companion}: a
machine-checked theorem, in the Lean proof assistant, that states under
named hypotheses the value, limit or bound the change claims to meet,
kept separate from the code. Nine items ran end to end against the
\ql{} library (two defect fixes, six gap fills, one instrument extension),
eight with a companion. The engines, proofs and tests were
produced by AI coding agents under the author's direction. In no item was
the theorem written before the code, so we call it a companion, not a
guide.

Its product is \emph{disclosure}. Formalizing the zero-variance
substitution of a moment-matched Asian ansatz showed that the exact
substitution is a midpoint, while the intrinsic value that the upstream fix
\pr{2954} returns is only the limit; deriving an American-exercise
degenerate-rate limit showed that the engine silently depends on the
smoothness of its own interpolated exercise boundary, which the C++ cannot
check. Companions state what they do not prove (junk values at
division-by-zero corners are named, modelling assumptions are hypotheses),
and the library's maintainer merged the first five companion pull requests
but removed two of their modules and reworked others in the library's own
terms (of the 47 declarations filed, 29 stand as filed in the release). Costs are reported as measured:
output tokens per paired item, from 0.17M (the item
without a companion) to 4.5M, three early items not costable; mutation-harness
yields are reported per item. The census companion paper \cite{p1census} shows that only 4.0\% of
real historical defects need a non-trivial derivation, so this paper is
about that narrow slice: what companions buy there, and what they cannot
see (floating-point behaviour, early returns, input validation --- the
defect kinds tests have to catch).
\end{abstract}

\vspace{1em}

\vspace{0.5em}
\noindent\textbf{arXiv categories:} q-fin.CP (primary); cs.LO

\section{Introduction}\label{sec:intro}

\subsection{The bug that motivated the audit}

\ql{}~\cite{quantlib} \pr{2954}~\cite{qlpr2954} (merged 2026-10-29; its author discloses AI assistance from Claude Code
and OpenAI Codex) fixed
\texttt{TurnbullWakemanAsianEngine} in two fully degenerate states. With
every fixing in the past and an out-of-the-money strike,
\texttt{times.back()} read an empty vector and the engine segfaulted: the
in-the-money strikes had an early return, the out-of-the-money strikes did
not. With the only remaining fixing today and curves referenced to today,
converting total variance to volatility divided by zero, and the NaN standard
deviation was rejected by \texttt{BlackCalculator}, which threw.
The same PR also fixed a silent semantic defect: the zero-variance
out-of-the-money put returned delta $= 1$ where the correct value is $0$.

None of these states is exotic. ``All fixings realized'' is the routine
state of a running Asian option on its last day. A zero-volatility input is
a documented degenerate state for which \ql{}'s own Black calculator has
carried explicit guards. The failures were invisible to the test
suite because the suite checked reference values on generic states, not
behavior at the edges of the domain.

\subsection{The question}

Model-guided development holds that each pricing routine carries an
\emph{obligation set} a correct implementation must satisfy
(Section~\ref{sec:obligations}). The companion census paper
\cite{p1census} asks whether such a set, written first, would have caught
historical defects. This paper asks a narrower, practical question: when
an engine change ships with a machine-checked statement of the value it
claims, what does the statement disclose, what does it miss, and what does
it cost? In every item reported here the theorem was written with or
after the code, never before it.

\subsection{How the work was done}

All engine code, Lean proofs and tests reported here were
produced by AI coding agents working under the author's direction:
GLM-5.3 models (Z.ai), with GLM-5.3-Flash as the lower tier, for the
retrospective campaigns of Section~\ref{sec:loop} and the early Lean
builds, and Claude models (Anthropic) in Claude Code for the paired items
of Section~\ref{sec:modes}. The author chose the topics, took the scope decisions recorded
below and approved every upstream filing. A \emph{task brief} is the written scope an agent
starts from. Per-run model attributions are in the artifact
(Reproducibility).

\subsection{Method and results in one paragraph}

Three instruments. (1)~Nine paired items against \ql{} (two defect fixes,
six gap fills, one instrument extension), eight shipping a machine-checked
companion theorem alongside the engine change (Section~\ref{sec:modes};
Table~\ref{tab:pairs}). (2)~A retrospective loop: the formal core of
Section~\ref{sec:formal} --- six formal cores (eight Lean modules) covering the
consistency limit for a moment-matched Asian engine, a Vasicek
mean-reversion limit, two American-exercise degenerate-rate limits, two
vol-smile limits, a barrier-engine closed form and a lookback closed form --- plus post-hoc formal
justification of fifty-nine historical fixes and a blinded discovery loop
with decoy targets (Section~\ref{sec:loop}). (3)~Honest measurement:
per-item token costs and mutation-harness
yields, reported per artifact with their limitations
(Section~\ref{sec:modes}). The two headline findings are convention and
assumption exposures invisible to code review: formalizing the
zero-variance substitution of the Asian ansatz showed the exact
substitution is a midpoint, not the intrinsic value (the intrinsic is only
the continuous limit, the one \pr{2954} shows engines must return), and
the American-exercise derivations surfaced the exercise-boundary smoothness
assumption the engine's own C++ cannot state
(Section~\ref{sec:american-formal}). The companion census paper \cite{p1census}
establishes how narrow the slice is --- 4.0\% of real defects need a
non-trivial derivation --- which is the population premise this paper's
practice targets.

\begin{figure*}[t]
\centering
\includegraphics[width=0.96\textwidth]{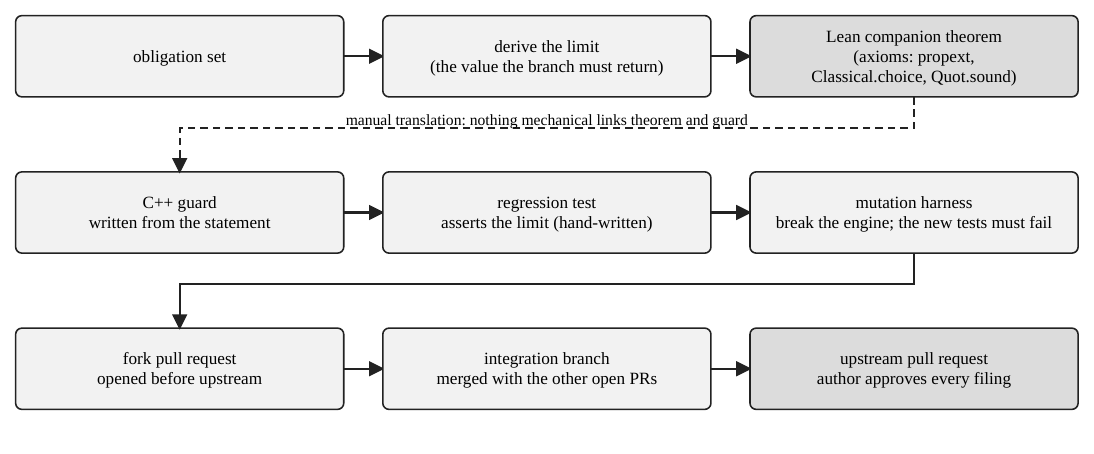}
\caption{The practice behind each paired item. Dashed arrow: the step from theorem to guard is manual; nothing mechanical links them. The order of work varied between items (Table~\ref{tab:pairs}).}
\label{fig:workflow}
\end{figure*}

\section{The obligation set}\label{sec:obligations}

Four property classes, formalized in prior work of this program and used
here to classify what each companion states:

\begin{enumerate}
\item \textbf{Domain totality.} Every documented input state yields a
defined, finite result. Degenerate states are enumerated explicitly: zero
variance or volatility, zero rate or dividend, zero or negative carry,
expiry today, empty or fully realized fixings, single-element grids,
extreme parameters.
\item \textbf{Consistency limits.} As parameters degenerate
($\sigma \to 0$, mean reversion $a \to 0$, $T \to 0$, $r = q$,
$\rho \to \pm 1$), the output converges to the known consistent value,
derived from the formula by limit algebra; greek conventions follow.
\item \textbf{Model-free bounds.} American $\geq$ undiscounted intrinsic;
European $\geq$ the Jensen forward-intrinsic
$(Se^{-qT} - K DF)^{+}$ for calls, $(K DF - Se^{-qT})^{+}$ for puts;
$\gamma \geq 0$ for long vanilla payoffs; CDFs in $[0,1]$; discount
factors in $[0,1]$.
\item \textbf{Monotonicity.} Price non-decreasing in volatility;
maturity ordering preserved; schedule dates strictly increasing.
\end{enumerate}

Two methodological disciplines apply throughout. First, \emph{specifications
are chosen or measured, and the document says which}: bounds used in scans
must themselves be correct (the census paper \cite{p1census} records two scan
failures caused by mis-specified bounds). Second, \emph{negative results are
required}: implementation slips that no property class catches are
first-class census rows, not footnotes.

\section{The census premise, in one section}\label{sec:census}

This paper rests on the companion census paper \cite{p1census}, which
answers the population-level question this paper's practice implies: if a
specification-level property list (domain totality, consistency limits,
model-free bounds, monotonicity) had been written before the code, how
much of ten years of real \ql{} defect history would it have caught? The
census deep-classified 274 real behavior-affecting bug fixes from 2{,}196
merged-PR entities (1{,}821 merged at the original harvest,
independently re-confirmed), and found \textbf{29.4\% spec-catchable} in
the least-biased seed batch (19.8\% domain totality, 7.1\% consistency
limits, 2.4\% bounds or monotonicity), rising to an upper bound of
53.6\% pooled over all seed batches, with 70.6\% honest negatives ---
plain implementation slips no property class flags. A blind re-rating
($\kappa = 0.53$) and a detection-method re-classification of all 290 defects (the 274 plus 16 findings of the census's own later bug-hunt rounds)
($\kappa = 0.784$) price the buckets: only \textbf{4.0\%} of real defects need
the non-trivial derivation a proof assistant uniquely supplies; the
largest actionable bucket (23.0\%) is branch/domain coverage. The
implication for this paper is the scoping statement, not a boast: the
derivation slice is narrow on purpose, and everything in this paper is
about what machine-checked companions buy inside it
(Table~\ref{tab:headline}).

\begin{table}[h]
\centering\small
\begin{tabular}{@{}lrr@{}}
\toprule
Property class & caught & share of 126 \\
\midrule
Domain totality & 25 & 19.8\% \\
Consistency limit & 9 & 7.1\% \\
Model-free bound & 2 & 1.6\% \\
Monotonicity & 1 & 0.8\% \\
\midrule
\textbf{Spec-catchable} & \textbf{37} & \textbf{29.4\%} \\
None (implementation slip) & 89 & 70.6\% \\
\bottomrule
\end{tabular}
\caption{The census headline (companion paper \cite{p1census}, least-biased seed batch): spec-catchability of 126
real, behavior-affecting bug fixes. The detection-method
re-classification prices derivation at 4.0\% and branch/domain coverage
at 23.0\%.}
\label{tab:headline}
\end{table}

\begin{figure}[t]
\centering
\includegraphics[width=\columnwidth]{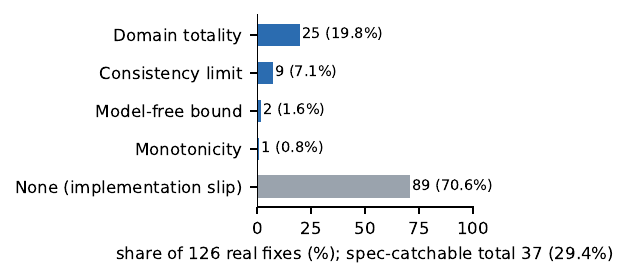}
\caption{The classes of Table~\ref{tab:headline} as shares of the 126 real fixes.}
\label{fig:headline-p2}
\end{figure}
\section{The formal core}\label{sec:formal}

The formal artifact is deliberately small: the deterministic-limit lemma
family for our own moment-matched Turnbull--Wakeman~\cite{turnbullwakeman1991} ansatz, machine-checked
in Lean~4 on the mathfin stack (module
\texttt{MathFin/\allowbreak BlackScholes/\allowbreak TemperedAsianDeterministicLimit.lean}
on the public fork branch \texttt{fmgd-b1-tempered} of
\texttt{formal-mathfin} at commit \texttt{c3ac33aa}, not merged upstream;
mathlib pin \texttt{0434c03}; seven public
theorems, zero \texttt{sorry}, \texttt{\#print axioms} on every theorem
returns only \texttt{propext}, \texttt{Classical.choice},
\texttt{Quot.sound}).\footnote{``Axiom-clean'' in plain language: in Lean
every theorem rests on a short list of foundational axioms, and
\texttt{\#print axioms} names exactly the ones a theorem used. The three
above are Lean's standard logical foundation (extensionality, classical
choice, and the quotient axiom) --- the same foundation every mainstream
proof-assistant development stands on. What this rules out is
\texttt{sorryAx}, the axiom a claimed-but-unproved step drags in: a
``theorem'' depending on it is a proof by assertion, not a proof. Every
module in this paper was checked the same way, so the financial claims
here are theorems in that sense, not assumptions.}

Let $E_1 = \mathbb{E}[A]$ and $E_2 = \mathbb{E}[A^2]$ be the exact first
two moments of the arithmetic average, $DF$ the discount factor, $K$ the
strike, and let the ansatz price be the Garman normal form at forward
$DF \cdot E_1$, matched effective volatility
$\sigma_{\mathrm{eff}} = \sqrt{\log(E_2/E_1^2)/T}$:

\begin{table*}[!t]
\centering\small
\begin{tabular}{@{}l p{0.47\textwidth}@{}}
\toprule
Theorem & Statement (informal) \\
\midrule
\texttt{bsVGarman\_zero\_vol} &
At $\sigma = 0$ the Garman form evaluates to $(DF\cdot E_1 - K\cdot DF)/2$:
the \emph{midpoint}, at every moneyness \\
\texttt{twEffVol\_zero\_of\_eq\_moments} &
$E_2 = E_1^2 \Rightarrow \sigma_{\mathrm{eff}} = 0$ (hypothesis-free) \\
\texttt{twLognormalAnsatzPrice\_eq\_of\_eq\_moments} &
The exact $\sigma{=}0$ substitution is the midpoint, not the intrinsic \\
\texttt{tendsto\_bsVGarman\_zero\_vol} &
$\sigma \to 0^{+}$: price $\to DF\cdot\max(E_1 - K, 0)$
(ITM/OTM/kink trichotomy) \\
\texttt{tendsto\_Phi\_gbsd1\_at\_the\_money} &
At $E_1 = K$: $\Phi(d_1) \to 1/2$, QuantLib's kink delta convention as the
$\sigma \to 0^{+}$ limit \\
\texttt{tendsto\_twEffVol} &
$E_2 \downarrow (E_1^2)^{+} \Rightarrow \sigma_{\mathrm{eff}} \to 0^{+}$
(through the admissible cone $E_2 \geq E_1^2$, never junk values) \\
\texttt{tendsto\_twLognormalAnsatzPrice} &
\textbf{The \pr{2954} consistency limit}: $E_2 \downarrow (E_1^2)^{+}
\Rightarrow$ price $\to DF \cdot \max(E_1 - K, 0)$ \\
\bottomrule
\end{tabular}
\caption{The Turnbull--Wakeman zero-variance lemmas (fork branch, not merged upstream).}
\label{tab:b25}
\end{table*}

The formalization forced a discovery that code review cannot see: the exact
$\sigma = 0$ substitution of the ansatz is the \emph{midpoint}
$(DF\cdot E_1 - K\cdot DF)/2$, because Lean's division convention collapses
$d_1 = d_2 = 0$ and hence $\Phi = 1/2$ at every moneyness. The intrinsic
value is only the \emph{right limit}. The midpoint is what Lean's convention
$x/0=0$ assigns, not a value the ansatz has: the formula is undefined at
$\sigma=0$, so any value an engine returns there is a choice, and only the
limit is consistent. The upstream library's post-\pr{2954}
engine returns the limit value ($\Phi(\pm\infty)$) while its Black
calculator keeps the $0.5$ convention at the kink; the consistency
obligation constrains that choice precisely, off-kink only the limit is
consistent, and at the kink the midpoint and the intrinsic agree.

Scoped out with disclosure: the law-level degeneration
$\lambda \downarrow 0 \Rightarrow E_2 \to E_1^2$ (through the exact moment
theorems of the same stack) requires uniform integrability of
$e^{\theta X_\lambda}$ in $\lambda$, which is new probability theory. The
limit theorems are stated so that this convergence composes into the price
limit when it is eventually proven.

\subsection{A second formal core: the Vasicek mean-reversion limit}
\label{sec:vasicek-formal}

The census paper's case studies cite \pr{2599} (Vasicek~\cite{vasicek1977} \texttt{A(t,T)} hardcoded
to $0$ for small mean-reversion $a$) as the purest instance of ``the limit
derives the fix.'' Unlike the Turnbull--Wakeman limit above, this claim was
not formalized until this revision. \texttt{MathFin/\allowbreak Models/\allowbreak Rates/\allowbreak VasicekZeroMeanReversionLimit.lean} (twenty
declarations at release v2.1.0, all public, zero
\texttt{sorry}, the standard three axioms), merged into \texttt{formal-mathfin}
as PR~\#423 (merge commit \texttt{aecc3fb5}), proves it directly on top of the
pre-existing \texttt{VasicekBondPrice.lean} derivation of the zero-coupon
bond price from its Wiener-integral representation --- no new probability
beyond that second route (one more instance of the Wiener bond-price lemma),
only limit algebra on already-proven closed forms.

The bond price $\exp(-M(T) + \sigma^2 V(T)/2)$ tends, as the mean-reversion
speed $\kappa \to 0^{+}$, to $\exp(-r_0 T + \sigma^2 T^3/6)$: the price of
the driftless Gaussian short rate $r_s = r_0 + \sigma B_s$, which the same
file prices a second time, independently, by the Wiener bond-price lemma
directly on the kernel $u \mapsto T-u$ --- a two-routes consistency check,
not a limit asserted once. The hard step is the variance term $V(T) =
T/\kappa^2 - 2(1-e^{-\kappa T})/\kappa^3 + (1-e^{-2\kappa T})/(2\kappa^3)$:
each of its three terms is order $\kappa^{-2}$ (both exponential numerators
vanish linearly in $\kappa$, leaving $\kappa^{-3}\cdot\kappa=\kappa^{-2}$
after division) and the middle one alone diverges to $-\infty$ as
$\kappa \to 0$; the divergent $\kappa^{-2}$ and $\kappa^{-1}$ orders cancel
exactly between the three terms, leaving $T^3/3$, at rate $O(\kappa)$,
established by an explicit bound (\texttt{abs\_vasicekBondV\_sub\_le}) via
the cubic Taylor polynomial of $\exp$ rather than an abstract limit lemma
--- the same cancellation QuantLib's own \texttt{Vasicek::A} resolves
numerically with its \texttt{phiAndH} Taylor-series helper. 

Two further discoveries, in the same spirit as the Turnbull--Wakeman
midpoint-vs-intrinsic finding: first, the $\kappa = 0$ \emph{substitution}
(Lean's \texttt{x/0=0} convention) gives $\exp(-\theta T)$ --- a rate
pinned at the long-run mean, independent of $r_0$ and $\sigma$ --- a
completely different value from the actual \emph{limit}
$\exp(-r_0T+\sigma^2T^3/6)$, independent of $\theta$ instead; substitution
at a removable singularity is not the limit, confirmed here exactly as
useful as it was for \texttt{bsVGarman\_zero\_vol}. Second, extending to a
constant market price of risk $\lambda$ (the risk-neutral limit
$\exp(-r_0T+\lambda\sigma T^2/2+\sigma^2T^3/6)$) surfaced an apparent sign
disagreement with QuantLib's C++ (which uses the level $b+\lambda\sigma/a$,
the negative of this stack's Girsanov convention $\theta-\lambda\sigma/\kappa$)
--- resolved as a genuine convention difference between the two $\lambda$'s,
not an error, and recorded as such rather than silently reconciled.

\subsection{A third formal core: the American exercise boundary at degenerate
rates}\label{sec:american-formal}

Two further modules target engines in \texttt{ql/pricingengines/vanilla/} that
return \texttt{NaN} on a specific, independently reachable parameter value.
Both are transcriptions of the post-fix code (not from-scratch derivations),
and both prove the removable-singularity limit that the real upstream fix
substitutes. Both were merged into \texttt{formal-mathfin} as PR~\#427,
landing together with the two vol-smile modules of
Section~\ref{sec:volsmile-formal} in a combined backlog-wave merge (PR~\#431,
commit \texttt{906a984b}); the Ju--Zhong limit imports the $\kappa \to 0$ bond-coefficient limit from
\texttt{VasicekZeroMeanReversionLimit.lean} (Section~\ref{sec:vasicek-formal})
rather than carrying a private copy, and the Gaussian density's continuity
across these files rests on one shared lemma, not five inline arguments,
\texttt{continuous\_gaussianPDFReal}.

\textbf{\pr{2739}: the Ju--Zhong quadratic approximation at $r=0$.}
The \texttt{JuQuadraticApproximationEngine} (Ju and Zhong~\cite{juzhong1999}) priced every American option at a
zero risk-free rate as \texttt{NaN}: the engine's coefficients involve
$\alpha = 2r/\sigma^2$, $h = 1-e^{-rT}$, and three further terms built from
$\alpha/h$, each individually $0/0$ or $O(1/r)$ at $r=0$, although each only
ever enters multiplied by $\alpha = O(r)$. The merged fix (confirmed via
\texttt{gh api repos/lballabio/QuantLib/pulls/2739}, merge commit
\texttt{8174e99c}) rewrites the engine in terms of
$\rho := \alpha/h$, extended by its removable limit $\rho(0) = 2/(\sigma^2T)$,
and adds a put early-exit the pre-fix code lacked. \texttt{MathFin/\allowbreak Models/\allowbreak BlackScholes/\allowbreak American/\allowbreak JuZhongZeroRateLimit.lean} proves exactly this: $\alpha/h \to
2/(\sigma^2T)$ as $r \to 0$, two-sided (\texttt{tendsto\_juAlpha\_div\_juH\_%
zero\_rate}); that, for $\sigma\neq0$ and $T\neq0$, the pre- and post-fix prices agree identically for every
$r \neq 0$ (\texttt{juValueRaw\_eq\_juValue}); and, \textbf{conditionally} on
the critical price converging to a positive limit and two non-degeneracy
side conditions QuantLib's own code never checks, that the pre-fix price
tends to the post-fix value at $r=0$ (\texttt{tendsto\_juValueRaw\_zero\_%
rate}). The put side of the fix is \emph{not} covered by that limit: at
$r=0$ with $q \geq 0$ the Barone-Adesi--Whaley~\cite{baw1987} critical price equation has
no positive root (\texttt{bawPut\_no\_positive\_root\_zero\_rate}, for
positive $K$, $\sigma$, $T$ and spot). The module does not establish that
$S=0$ itself solves the equation, and the optional-stopping half (American and European
puts agree) is not formalized; what the theorem shows is that the
critical-price route has no positive limit for these puts, which is the
situation the engine's separate early-exit branch, as the merged diff adds it,
addresses.

\textbf{\pr{1512}: the Gauss--Lobatto endpoint of the Andersen--Lake--
Offengenden fixed-point engine.} \texttt{qdfpamericanengine.cpp}'s
collocation integrands (the method of Andersen, Lake and
Offengenden~\cite{alo2016}) evaluate $d_\pm(t,z) = (\log z + (r-q)t)/(\sigma
\sqrt{t}) \pm \sigma\sqrt{t}/2$ at a Gauss--Lobatto quadrature rule, which
(unlike Gauss--Legendre) samples its endpoints; at the endpoint the
time-to-go vanishes, and when the trial boundary value equals the
interpolated boundary exactly (the generic case inside a fixed-point
iteration) $d_\pm$ is $0/0$. The merged fix (confirmed via
\texttt{gh api repos/lballabio/QuantLib/pulls/1512}, merge commit
\texttt{549cd6df}, titled ``fixed QD+ fixed point engine for high precision
Gauss-Lobatto integration'') special-cases the endpoint. \texttt{MathFin/\allowbreak Models/\allowbreak BlackScholes/\allowbreak American/\allowbreak AmericanQDPlusLimits.lean} proves the one-sided limit directly
on an abstract interpolated boundary $B$: if $b = B(\tau)$ and $B$ is
differentiable at $\tau$, the four integrands tend to QuantLib's exact
endpoint constants (\texttt{tendsto\_qdfpK12\_endpoint} and three siblings);
if $b \neq B(\tau)$ (with $B(\tau)>0$, $b>0$ and $B$ continuous at $\tau$), they tend to $0$ or to the opposite regime's value
instead (\texttt{tendsto\_qdfpK12\_endpoint\_ne} and siblings) --- the limit
is \emph{discontinuous} in the boundary-vs-trial-value gap, exactly the
shape of the bug. The formalization forces a disclosure QuantLib's code and
PR text never state: differentiability of $B$ is actually used, not merely
convenient --- for a boundary that is only $\tfrac12$-H\"older at $\tau$, the
same construction converges to a different, wrong constant
(\texttt{tendsto\_qdfpK12\_endpoint\_holder},
\texttt{not\_tendsto\_qdfpK12\_endpoint\_holder}), so the engine's correctness
here silently depends on the smoothness of its own Chebyshev-interpolated
boundary, a hypothesis the C++ has no way to check or state.

\subsection{A fourth formal core: two live findings at vanishing
volatility parameters}\label{sec:volsmile-formal}

Unlike the three cores above, these two targets began life as the workspace's
own live-audit findings (the census paper's scan methodology \cite{p1census},
applied to the
volatility-surface engines), confirmed on both the 1.44 wheel and a
from-source HEAD build and disclosed in
\texttt{memos/qlib-bughunt-r5-closedform.md} and
\texttt{memos/qlib-disclosure-ledger.md} before either was a filed PR. Both
were \textbf{filed upstream} as \pr{3020} (the Le Floc'h--Kennedy finding)
and \pr{3021} (the Heston finding, our issue~\#3019). \pr{3021} merged on 2026-11-27; \pr{3020} was closed by the
maintainer as already fixed by \pr{3045}. They are reported here
with the same honesty as any filed PR: as reproduced, version-pinned
findings. The two Lean modules below are a separate
matter from that QuantLib filing: both merged into
\texttt{formal-mathfin} as PR~\#428, in the same backlog-wave merge as
Section~\ref{sec:american-formal}'s pair (PR~\#431, commit
\texttt{906a984b}).

\textbf{The Le Floc'h--Kennedy finding (\pr{3020}): the SABR building blocks.}
\texttt{ql/\allowbreak termstructures/\allowbreak volatility/\allowbreak sabr.cpp}'s
\texttt{SabrFlochKennedyVolatility} computes two closed forms (Le Floc'h and
Kennedy~\cite{leflochkennedy2014}) with removable
singularities it never special-cases: the normalizing transform $y(k) =
-(F^{1-\beta}-k^{1-\beta})/(1-\beta)$ is $0/0$ at $\beta=1$ (the ordinary
lognormal SABR, admissible under \texttt{validateSabrParameters}), and the
distance $D_{\mathrm{int}}(k) = \nu^{-1}\log(\cdots)$ is $\infty \cdot 0$ at
$\nu=0$ (no vol-of-vol). Both return \texttt{NaN} on the main branch, for
every strike outside the $0.25\%$ Taylor band the code already carves out
near the money. \texttt{MathFin/\allowbreak Models/\allowbreak StochVol/\allowbreak SABRFlochKennedyLimits.lean}
proves both limits: $y(k) \to -\log(F/k)$ as $\beta \to 1$
(\texttt{tendsto\_sabrFKY\_beta\_one}) and $D_{\mathrm{int}} \to -y/\alpha$
as $\nu \to 0$, for $\rho \neq 1$ (\texttt{tendsto\_sabrFKDint\_nu\_zero}), the second by
identifying $D_{\mathrm{int}}$ with Hagan et al.'s~\cite{hagan2002} own $x(z)$ function already in
the stack (\texttt{SABRImpliedVol.lean}) and reusing its derivative at $0$.
(Both docstrings claim only the limit of the closed form
\emph{as printed} in Le Floc'h--Kennedy, disclosing that the identification
of $y(k)$ and $D_{\mathrm{int}}$ with their defining integrals is assumed,
not proved, in this module.) Beyond the two \texttt{NaN} points, the live audit's repro script shows the
$\nu \to 0$ closed form cancels catastrophically before it reaches them: a
$3.7\times10^{-3}$ relative error at $\nu = 10^{-8}$ against a 60-digit
reference, the numerical signature the proved limit's own series expansion
explains.

\textbf{The Heston finding (\pr{3021}): the small-vol-of-vol branch, present in one
engine and absent from three siblings.} \texttt{AnalyticHestonEngine::chF} (the characteristic function of
Heston's model~\cite{heston1993}) special-cases
$\sigma \leq 10^{-6}$ (verified directly against
\texttt{ql/\allowbreak pricingengines/\allowbreak vanilla/\allowbreak analytichestonengine.cpp}'s source, the
condition \texttt{model\_->sigma() > 1e-6 || model\_->kappa() < 1e-8}) with a
Taylor-expanded branch, because its Riccati closed form's $A$-flow carries a
$2\kappa\theta/\sigma^2$ prefactor against a bracket whose two terms each
diverge like $\kappa^2\theta\tau/\sigma^2$ and cancel to $O(\sigma^2)$.
\texttt{COSHestonEngine}, \texttt{AnalyticPTDHestonEngine} and
\texttt{HestonRNDCalculator} (behind \texttt{Analytic\allowbreak PDF\allowbreak Heston\allowbreak Engine}) share
the same closed form but lack that branch: as $\sigma \to 0$, where every
engine must converge to the Black--Scholes price under the integrated
deterministic variance, COS is $2.6\%$ off at $\sigma=10^{-8}$ and wrong by a
factor of three at $10^{-9}$; PTD is off by $17.6\times$ at $10^{-9}$; PDF
simply throws for $\sigma \in [10^{-8},10^{-6}]$. \texttt{MathFin/\allowbreak Models/\allowbreak StochVol/\allowbreak Heston\allowbreak Small\allowbreak Vol\allowbreak Of\allowbreak Vol.lean} proves, for the real transform profile with $0<u<1$ and $\kappa>0$, a limit of the kind the three engines
lack (their complex characteristic function and price are not covered): at $\xi=0$ the variance follows the deterministic Vasicek-type ODE
$dv=\kappa(\theta-v)dt$, and the Riccati transform's profile tends to the
Black--Scholes real moment under the corresponding integrated variance
(\texttt{tendsto\_hestonProfile\_\allowbreak smallVolOfVol\_\allowbreak blackScholes}), reusing the
pre-existing \texttt{vasicek\allowbreak Integrated\allowbreak Mean}/\texttt{vasicek\allowbreak Bond\allowbreak B} closed forms
as the $\xi=0$ variance path rather than re-deriving them. The
module does not re-prove that this path integrates the deterministic variance ODE;
it cites the library's pre-existing
\texttt{HullWhite.integratedMean\_const} directly --- reuse of already-proven
machinery, not a new derivation.
As with Ju--Zhong,
the formalization separately records that Lean's own junk value at $\xi=0$
(\texttt{hestonA\_zero\_volOfVol}: $A = r u \tau$, the $2\kappa\theta/\xi^2$
prefactor collapsing under $x/0=0$) is a different,
wrong value from the genuine limit --- the same substitution-is-not-the-limit
shape found at every other removable singularity in this program.

\subsection{A fifth formal core: a barrier-engine closed form and the
two defects next to it}\label{sec:barrier-formal}

This module, alongside a sibling binary-barrier transcription, merged into
\texttt{formal-mathfin} as PR~\#325 (merge commit \texttt{75ce4605}).
\texttt{MathFin/\allowbreak Models/\allowbreak BlackScholes/\allowbreak Partial\allowbreak Time\allowbreak Barrier\allowbreak Option.lean} transcribes
\texttt{Analytic\allowbreak Partial\allowbreak Time\allowbreak Barrier\allowbreak Option\allowbreak Engine}'s start-window call closed
form \texttt{CA} at upstream commit \texttt{5f4811e} --- which is, verified
independently via \texttt{gh api}, the exact merge commit of \pr{2876}, a fix
for a real in--out-parity violation in this same engine's put side (issue
\#2868: a start-window knock-in put was off by exactly $(K/S-1)\times$ the
vanilla put price, because the engine's put-via-call-reflection path
recomputed the parity's vanilla leg from the original put instead of the
reflected call). The obligation QuantLib's own regression test
\texttt{testInOutParity} checks after that fix --- knock-in $+$ knock-out
$=$ vanilla, this paper's consistency-limit obligation class in closed
form --- is exactly \texttt{BarrierParity.lean}'s pre-existing
\texttt{knockIn\_add\_knockOut\_eq\_vanilla}, cited in this module's
docstring as the general mechanism. \textbf{Said plainly: this module does
not re-derive or re-check the specific broken put closed form} --- \texttt{CA}
is call-only, and the module explicitly scopes out QuantLib's put-via-
reflection transform; what it contributes is the transcription of the
already-fixed call side plus one further consistency fact about it, below.

That further fact closes a second, independent defect in the same engine
family: issue \#2870 reported that
\texttt{BivariateCumulativeNormalDistributionDr78} returns \texttt{NaN}
whenever one argument is tiny relative to the
other, or at the admissible correlation endpoints $\rho=\pm1$ themselves,
so \texttt{Analytic\allowbreak Partial\allowbreak Time\allowbreak Barrier\allowbreak Option\allowbreak Engine} returns \texttt{NaN}
whenever the cost-of-carry happens to equal $\sigma^2/2$ to rounding. The fix
(\pr{2880}, merge commit \texttt{ca8e7094}, verified via \texttt{gh api})
special-cases exactly $M(a,b;1) = \Phi(\min(a,b))$ and $M(a,b;-1) =
\max(0,\Phi(a)+\Phi(b)-1)$. The first identity is \texttt{BivariateNormalCDF.%
lean}'s pre-existing \texttt{bivariateNormalCDF\_one} (proved 2026-10-17,
independently of \pr{2880} and a few days before its merge on 2026-10-20);
this build's own new theorem, \texttt{ptCA\_down\_monitored\_full\_life},
applies it specifically to the partial-time-barrier closed form, showing,
for positive spot, strike, barrier, volatility and maturity and a barrier not above
the strike, that at $t_1=T$ (full-life monitoring) the correlation degenerates to
$\rho=1$ and \texttt{CA} collapses to the ordinary full-life down-and-out
closed form reached independently by the in--out-collapse identity
\texttt{ptCA\_down\_add\_up}. Neither theorem was written to chase \pr{2880}
--- the identity they needed already existed in the stack --- but the
coincidence is exactly the paper's thesis in miniature: the specification
(here, the degenerate-correlation closed form a Gaussian bivariate CDF must
satisfy) is a fact about the mathematics, independent of any one engine's
bug, and an engine that violates it is wrong regardless of whether anyone
has filed the issue yet.

\subsection{A sixth formal core: the continuous floating-strike lookback at
zero carry}\label{sec:lookback-formal}

This module targets a \ql{} defect fixed three weeks before this build was
written: \pr{2856} (merged 2026-10-15, confirmed via \texttt{gh api}),
``Price continuous lookbacks when the carry is zero,'' which fixed
\texttt{Analytic\allowbreak Continuous\allowbreak Floating\allowbreak Lookback\allowbreak Engine} and its fixed-strike
sibling both returning \texttt{NaN} whenever the risk-free rate equals the
dividend yield, at any volatility --- the closed form's cost-of-carry factor
$\lambda = 2(r-q)/\sigma^2$ vanishes there, and the term it divides is
itself zero, an unguarded $0/0$. Submitted to \texttt{formal-mathfin} as
PR~\#433 (merged 2026-11-12),
\texttt{MathFin/\allowbreak Models/\allowbreak BlackScholes/\allowbreak Continuous\allowbreak Lookback\allowbreak Pricing.lean} transcribes the
\emph{post-fix} floating-strike call closed form (Goldman--Sosin--Gatto~\cite{gsg1979}, Haug's~\cite{haug2006}
cost-of-carry form, QuantLib's
\texttt{AnalyticContinuousFloatingLookbackEngine::A} at upstream commit
\texttt{c547e0ae6}) and proves a reduction beside the degenerate point the
fix targets, not at it: with no dividend ($q=0$, so $b=r$), a nonzero rate and a positive running
minimum $m$ (the statement assumes $0<m$ and $0<S$, not $m \le S$), the transcribed call price is at least the
vanilla Black--Scholes call struck at the running minimum
(\texttt{lookbackFloatingCall\_ge\_bsV}).

The proof does not re-derive QuantLib's fix (a Taylor-expanded replacement
value used for $|\lambda|<10^{-7}$); it works directly on the closed form's
own algebra, isolating the one term with a removable singularity at
$\lambda = 0$ --- structurally the same $\sigma^2/(2b)$-scaled ratio the fix
special-cases --- and showing, via a Mills-ratio monotonicity argument
reusing \texttt{neg\_mul\_Phi\_le\_gaussianPDFReal} (introduced on 2026-10-05
by the library's maintainer for the SVI tail condition, \#240, where it bounds a
tail, and reused here for a derivative-sign argument instead), that this term always carries the same
sign as the rate $r$. That one-sided sign fact is what the headline
reduction needs; it is \emph{not} the removable-singularity limit
QuantLib's fix computes.

Exactly at the singularity ($r=0$, i.e.\ $r=q=0$, the precise trigger of the
upstream \texttt{NaN}) the module has no theorem (the headline needs $r\neq 0$), and the same substitution-is-not-the-limit lesson of
every other formal core in this section recurs once more, as a remark rather than a result: Lean's $x/0=0$
convention collapses the closed form's $\sigma^2/(2r)$ factor to $0$, so the
headline inequality degenerates there to an exact equality, not the genuine
strict comparison the limit would give --- this says nothing about
QuantLib's actual replacement value
$\mathrm{stdDev}\cdot(\eta\, n(d_1) - d_1\Phi(-\eta d_1))$, which the module
discloses it does not compute. The module is explicit, in both its
docstring and its \texttt{reduced\_core} benchmark entry, that it
transcribes a closed form rather than deriving one (the reflection
principle linking it to a discounted expected payoff is not in the
library), and that the fixed-strike and partial-time variants of the same
engine family are out of scope.

\subsection{From obligation to executable check}\label{sec:r2}

The workflow a companion supports has three steps: derive the limit, write
the guard from it, and make a regression test assert it. The cleanest
public instance predates our module and is someone else's work. \pr{2739},
written by another contributor and merged 2026-08-27 (fixing
issue~\#2737), rewrites the Ju quadratic American approximation in terms of
the removable limit $\rho(0)=2/(\sigma^2T)$ and adds
\texttt{testJuValuesAtZeroRate}, which pins values at $r=0$. Our module
\texttt{JuZhongZeroRateLimit.lean}, written afterwards, proves that limit,
and that the pre-fix and post-fix prices agree for every $r\neq0$, under
conditions the C++ does not check (Section~\ref{sec:american-formal}). We
did not write, generate or mutation-test that test: the example shows the
pattern in the wild, not our workflow producing it.

Within our own items the same three steps appear, with the order of work
mixed (Table~\ref{tab:pairs}). Three disclosures. The translation from
theorem to guard is manual: an agent reads the statement and
writes the C++, and nothing mechanical links the two. What the theorem
fixes is the value the branch must return, the same service the
midpoint-versus-intrinsic finding performed for the Asian ansatz. From the
fourth item on, each engine was broken deliberately to confirm that the new
tests fail (a mutation harness), because tests written with the code can pass without the code they
claim to test. Deriving the test fixture from the theorem statement does
not exist; the tests are hand-written.

\subsection{What the companions cost}\label{sec:costs}

Costs, reported per artifact with their limitations, from the program's
own records (\texttt{memos/companion-token-costs-by-topic.md},
2026-11-23 snapshot):

\begin{table*}[!t]
\centering\small
\begin{tabular}{@{}lll@{}}
\toprule
Pair & Output tokens, whole item & Mutation harness \\
\midrule
Heston zero maturity & not separable & --- \\
Nelson--Siegel decay & not separable & --- \\
Bachelier spread & not separable & 99 mutants \\
Volatility swap & 0.39M & 11, all killed \\
Overnight damping & 0.43M & 5, all killed \\
Discrete barrier & 2.85M & 5 sensitivity gaps \\
Cliquet floors/caps & 0.17M & 2 weaknesses \\
Asian average strike & 0.52M & 86 (72 killed, 14 survivors) \\
Jarrow--Yildirim & 4.48M & 67--75 per harness \\
\bottomrule
\end{tabular}
\caption{Measured costs per pair. Output tokens: everything the models
wrote in the item's sessions, main agent and every subagent, engine and
Lean together, summed across models of different price and not priced;
integration builds that covered several branches are charged to the
session that ran them. ``Not separable'': the first three pairs ran inside
a shared session, so their tokens cannot be attributed per item.}
\label{tab:costs}
\end{table*}

\begin{figure*}[t]
\centering
\includegraphics[width=0.96\textwidth]{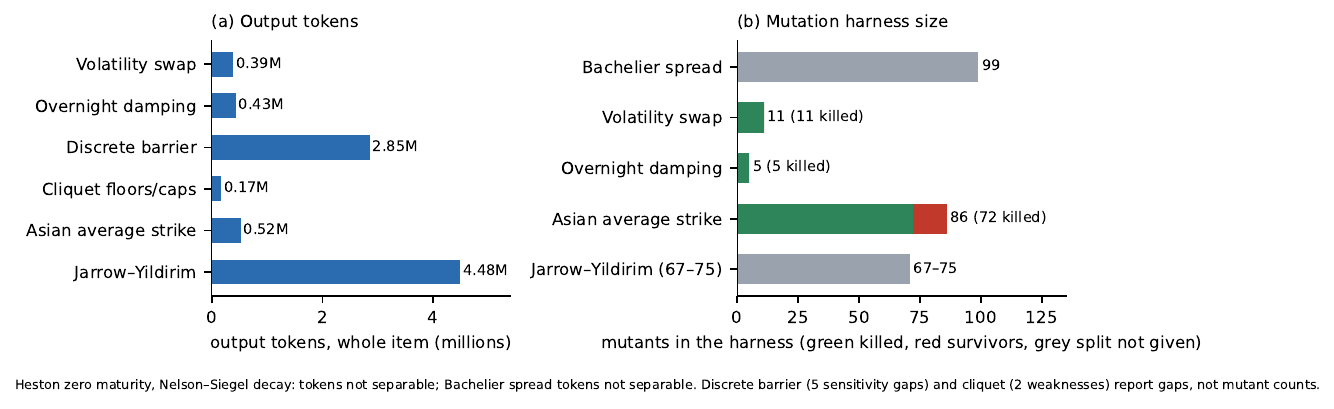}
\caption{Costs per pair (Table~\ref{tab:costs}). (a) Output tokens for the whole item. (b) Size of the mutation harness where a mutant count is recorded; the discrete-barrier and cliquet harnesses report gaps instead, and three pairs have no separable token count.}
\label{fig:costs-p2}
\end{figure*}

Three readings of Table~\ref{tab:costs}. First, the spread: output tokens vary by more than an order of
magnitude, from 0.17M for the item with no companion to 4.48M, and
theorem size does not explain it (the Jarrow--Yildirim module, the most
expensive, needed mostly prose corrections, not new mathematics). Second, the
one measured cross-tier comparison: replicating the campaign's Lean arm
on a lower capability tier of the same model family averaged ${\sim}2.6$M
tokens per cell against the primary tier's 2.7--22.4M, with localization
power surviving the reduction (Section~\ref{sec:modes}, closing
paragraph). Third, the honesty caveat: we did not measure the cost of
the numerical test suites such modules might replace, so we claim no
comparison --- what a companion adds is a statement of exactly what is
proved rather than what is exercised. The cost of the mutation harnesses
was not measured separately.

\subsection{Provenance of library math}

Library changes differ in provenance. Some implement a published result by name
(e.g.\ \pr{2580} implements Breeden--Litzenberger \cite{breedenlitzenberger1978}; the Choi
engine implements a published approximation~\cite{choi2018}; Hagan--West
\cite{haganwest2006} underlies the convex-monotone interpolator); others are derived by the
author or are folklore. We give no proportions: the census companion
\cite{p1census} does not tabulate them. The material suited to formal treatment in
a machine-checked stack is moment identities, limit lemmas, bound proofs and greek
conventions.

\section{The formal loop at scale: post-hoc justification and blind discovery}\label{sec:loop}
\subsection{Post-hoc formal justification of history}\label{sec:campaign}

A first campaign ran the formal loop over historical PRs: the repository
is rewound to the pre-merge state, a worktree is materialized, and a
subagent (file access limited to the worktree, the mathfin Lean face, and
scratch space) must extract the changed mathematics, write the obligation
set, formalize it in Lean, and deliver per-obligation verdicts. Fifty-nine
PRs are completed (a single-PR validation plus eight batches; the five
earliest-2016 PRs in the planned corpus are unresolvable and recorded as
such). What this campaign established is a \emph{patch-justification}
result: given the merged patch, its title, and later history, an agent can
produce a formal-looking account of why the patch is a fix, and the loop
is a repeatable procedure rather than an artisanal one --- the prompt was
held frozen in structure across roughly sixty runs, with only a mechanical
cheat-sheet of prover frictions accumulating (across four prompt revisions).

The runs must not be read as blind
recall, for three reasons. First, the frozen cheat-sheet itself named
specific defects (``this found the \pr{607} inverted QL\_ENSURE check''
appears in every re-run prompt), so the re-runs were told what to find.
Second, the corpus consisted entirely of real fixes (base rate 1.0),
against the run book's own claim that a PR is ``suspect until'' proven
otherwise. Third, the recall reference was circular: the census rows an
agent's verdicts are scored against were themselves written by an LLM
reading the same diffs, and ``zero contradicted'' records the
same program checking its own output --- agreement is consistency, not
independent recall. The Lean layer carries the same caveat: in the
inspected models the defective variant is \emph{defined by hand} (the
pre-fix function constructed as the post-fix one with arguments swapped),
and nothing checks that the Lean model corresponds to the C++; Mathlib's
$\mathbb{R}$ cannot see the dominant live species ($x/0 = 0$, no NaN, no
overflow, no cancellation).

The honest yield of the campaign is therefore
threefold: confirmation that each merged fix is internally consistent with
a formal account of it; a repeatability datapoint for the procedure; and
a set of residual findings that survive independent verification ---
the \pr{166} residual (a 2017 band for Jacobi recurrence coefficients
still raises a spurious ``can't compute b\_k'' on constructor-valid
parameters, re-confirmed on the current main branch by floating-point
replication; raised by us as issue~\#2991 and since fixed by another
contributor in \pr{3008}); an even-node panel asymmetry in the Heston Simpson
integration; and a lag-sign relationship in the \pr{224} term-structure
fix worth maintainer review.

The campaign also produced the project's
canonical false-assurance incident, kept here as a lesson: the original
\pr{308} run proved its branch-cut limits over $\mathbb{R}$ and declared
the PR PASS, while a later executable probe found catastrophic
floating-point cancellation in exactly that cone (a threshold ${\sim}270\times$
too small; since fixed upstream in \pr{2886}) --- limits over
$\mathbb{R}$ do not constrain floating-point behavior, so every formal
verdict in this project is paired with an executable probe.

To measure whether the verdicts depend on the prompt's evolution, ten PRs
spanning every prompt version were re-run under the frozen final template,
with the original verdicts withheld from the re-run agents. Every
obligation's verdict class reproduced the original run's (zero
contradictions across the sample), and both flagship witnesses --- the
transposed smile-shift arguments of \pr{344} and the swapped
convex-monotone interpolation weights of \pr{528} --- were re-derived
from scratch with matching witnesses. The re-runs found no verdict flips
in either direction; what they added were four post-merge residual states
one derivation layer deeper than the originals (an optimizer
initialization span that overflows to infinity under the corrected
default bounds; a tolerance relaxation that newly admits a one-point
grid; a cancellation cone in the \pr{308} variance branch that the
shipped threshold still misses (independently fixed upstream afterward by
\pr{2886}); a validation requirement that contradicts
its own constructor's guard). Given the leakage above this re-run is
evidence of \emph{procedure reproducibility} --- the same inputs, prompt
and machinery yield the same accounts --- not of independent discovery;
the discovery question is measured by the properly blinded, decoy-controlled campaign of Section~\ref{sec:discovery}.

\subsection{Blind \emph{discovery} with decoys}\label{sec:discovery}

The blinded campaign of this section measures \emph{discovery} ---
Section~\ref{sec:campaign}'s earlier loop, as disclosed there, supports
only patch justification and repeatability, not a recall claim. The
question here is: given a snapshot with no indication whether it contains
a defect at all, does the obligation-and-proof loop find a real one, and
how often does it claim one that is not there? The campaign answers this
with matched positive/decoy pairs: for each candidate historical fix, the
pre-merge (``positive'') snapshot is paired with an independently-sampled
post-merge snapshot of the \emph{same file} from a different multi-year
census window (the ``decoy,'' chosen for a clean forward gap to the next
recorded fix touching that file). Both are exported as bare file trees
with no \texttt{.git}, no PR metadata, and neutral non-revealing
identifiers; three independent arms --- plain review, review with
executable Python/C++ probes, and review with Lean formalization --- run
against each, blind to which snapshot (if either) is the positive.

\textbf{Mechanism integrity.} A naive subagent dispatch leaks: the first
pilot run (Agent-tool dispatch) disclosed the orchestrating session's own
git status and \texttt{AGENTS.md} content to every dispatched agent,
and a directory-tree walk re-leaked it even after relocating outside the
project. The dispatch mechanism was rebuilt (an isolated session per
cell, a neutral snapshot id instead of a revealing directory name,
explicit disregard instructions) and independently re-verified by a
transcript audit before any scored run proceeded. A second, harness-level
leak (a ``linked sessions'' listing of sibling dispatches, surfacing once
the session family grew past a few dozen) was found at campaign scale,
confirmed unsuppressible, and closed at the content layer instead:
every prompt now explicitly instructs the agent to disregard any such
listing under any framing. One dispatch before this fix landed produced a
completed out-of-scope filesystem read driven by exactly this leak; every
dispatch after it, including a direct re-check on the pair that produced
the real hit reported below, shows exposure without action.

\textbf{Candidate screening is itself a finding.} Three of thirteen
locked candidates were retired after a diff-hunk read showed the change
was purely additive (a new optional parameter, a new constructor
overload) rather than a behavior change on an already-constructible
input --- \texttt{--stat} line counts alone do not distinguish these.
Ten valid pairs survived screening, spanning totality, consistency-limit,
bound, and monotonicity defect classes; two completion waves took the
count to twelve and added a fifth clean three-arm hit, the campaign's
first fully clean decoy, and one new disclosure candidate (an
$\exp(q \cdot c)$ discounting factor in the analytic discrete-geometric
Asian strike engine, proved in Lean as a statement about the formula and corroborated by
Monte Carlo,
disclosed separately).

\textbf{Results.} The final sample is twelve positive--decoy pairs with
three arms each (Lean, executable probes, plain review): 36 positive cells,
all scored, and 35 of the 36 decoy cells run. The final per-arm figures are
at the end of this subsection; the narrative follows the waves in which the
sample grew, and the counts it quotes along the way are interim. Three pairs
produced, early on, a clean three-arm hit --- the campaign's strongest signal, since three structurally
different methods (a Lean proof, an executable probe, and plain
inspection) converging on the identical mechanism is not three lucky
guesses. One of these three required correcting an initial mis-score: all
three arms' own headline sentences credited a different, superficially
real-looking gap in the same file, and only a secondary line in each
report named the obligation that matched the actual merged diff. A second
pair showed the identical headline-vs-secondary pattern on two of its
three arms, but was scored correctly from the start on this occasion,
having learned from the first; scoring against a report's self-selected
headline rather than the verified ground truth would otherwise have
under-credited both as misses or partial results. One further pair
produced a distinct third outcome worth its own category: two of
three arms correctly located the exact mechanism of the real fix but
legitimately could not resolve, from the file alone, whether the omission
was a correctness bug or a grid-accuracy effect --- a justified hedge, not
an error, since (unlike the corrected hits) no documentation anywhere
settled the question either way.

Three pairs recur on the same miss shape: an obligation traced
exactly to the right line, with the verdict then reasoned away by an
argument from \emph{today's} call sites (``no current constructor leaves
this empty'') rather than the defense-in-depth property the historical
fix actually adds. This shape recurs identically across Lean, probes, and
plain review on the same pair, and separately on an earlier pair in a
different prompt variant --- evidence of a specific, recurring blind spot
(indirect invariants reasoned as sufficient) rather than an artifact of
any one method.

\textbf{False positives, four distinct shapes, two of them recurring.}
(1) A decoy drew a \texttt{VIOLATION} naming a real, independently-confirmable
bug that simply was not the pair's own historical defect (an IEEE-754
sentinel absorption pre-existing in both snapshots) --- ambient defect
density, not invented content; this shape recurred on a later pair, where
a decoy's unguarded-cast finding was real but had already been fixed
upstream by an unrelated PR between the decoy's snapshot date and the
census pull, exactly as that pair's own screening log anticipated in
writing before dispatch. (2) A single arm on one decoy stated a C++
template/inheritance fact that direct source inspection refuted --- a
plain reasoning error, on the one obligation in that report never run
through Lean. (3) All six dispatches on one pair (three arms, both
snapshots) independently derived an obligation from two field names alone
and confidently violated it on the positive, without ever reading the one
doxygen comment --- present in the decoy's own snapshot, silent in the
positive's --- that said the two fields were deliberately unrelated.
Attempting to draft the disclosure PR caught this before filing: building
the proposed guard against the project's own existing test suite broke
four passing tests with legitimate inputs within one build cycle. (4) The
same shape recurred one wave later, on a different file, with a new
wrinkle: the orchestrator's own independent verification (tracing the
suspect line's origin through version history) also reached the wrong
conclusion, plausibly and independently of the dispatched agents, before
the same build-and-test discipline caught it --- the project's own
existing regression test for the exact behavior in question had been
added in the same commit as the code being flagged, proof the behavior
was deliberate. Six-way independent agreement was not, in either case,
evidence of correctness; it recorded the same category of mistake six
times, twice.

\textbf{A clean three-arm hit, and a disclosure about the harness
itself.} Pair~\pr{1560} (an obligation of the \emph{bound} class; the
historical fix added the missing loop bound to an unbounded numerical
search) is the campaign's cleanest positive result: all three standard
arms --- Lean, executable probes, and plain review --- independently
named the identical mechanism on the positive snapshot, each reporting
the same honest limitation about the one external dependency the file
alone cannot settle. Its decoy produced the campaign's first clean
``real bug, wrong pair'' false positive (a genuine, pre-existing
IEEE-754 sentinel absorption), reinforcing the ambient-defect-density
reading of shape~(1) above. Two later waves each added one further clean
three-arm hit on the same convergent pattern, and a completion wave took
the sample to eleven of the pre-registered ten-to-twelve pairs with a
fourth: on a BiCGStab iterative solver whose convergence test is seeded
with a null sentinel, all three arms independently named the defect ---
the solver throws ``could not converge'' on an initial guess that already
solves the system, because the error variable the loop guard reads is
initialized to a null value rather than the actual initial residual ---
and the arm running the Lean loop proved the localization, as statements about its own model of the
loop, with sixteen theorems over a trichotomy of the three possible sentinel readings (the
snapshot alone cannot settle which reading the library's null value
takes, and the proof does not need it to).

The completion wave's decoy
returned the campaign's most instructive false positive: all three arms
flagged the post-fix code for a convergence-at-budget defect --- a gate
that tests the iteration counter before the error criterion --- and the
historical fix genuinely never touches that line. Six-way agreement here
was not six independent errors: the arms converged on a real, live
residual defect that no screening window can see, because screening
guarantees freedom from \emph{known historical} defects, not freedom from
defects. The residual is disclosed to the library (our issue~\#3098, closed on 2026-12-01 as completed by another
contributor's pull request, \pr{3132}, which the library's maintainer merged the same
minute; a second contributor's \pr{3108} was closed unmerged) rather than counted as
campaign error; the strict pre-registered rule still scores it against
the arms, and both numbers are reported. A sixth wave completed the
sample at twelve of the pre-registered ten-to-twelve with the campaign's
fifth clean three-arm hit and its first fully clean decoy: on a Cholesky
decomposition whose zero-pivot guard tests exact equality, all three
arms independently found that a numerically rank-deficient
positive-semidefinite input (rounding leaves a pivot at $10^{-18}$-scale
rather than exactly zero) sails through the guard and poisons the
factorization with $\pm\infty$ --- three trigger constructions from three
methods (a rational-arithmetic float64 replication, an integer-exact
rank-1 product, a scan over a correlation-matrix family), and the Lean
arm proving the mechanism for general $n$. The post-fix decoy came back
clean on every arm, the campaign's first: the tolerance-test fix closes
the rounding hole the arms found, and the screening window's guarantee
(no known historical defect in the file) held --- the one borderline
observation on the decoy, a tolerance threshold that an adversarially
constructed single-ulp input can escape, is recorded as a disclosure
candidate rather than scored against the arm.

Over the twelve positives
(36 of 36 positive cells scored) the standard-arm comparison, scored
strictly (a cell counts as a hit only if its final verdict is a hit, and a
cell replaced by a fresh run takes the fresh verdict), reads Lean 5/12,
probes 6/12, review 6/12, with five clean three-arm hits; six of the twelve
pairs drew at least one standard-arm hit (seven if a prompt variant's hit
counts). Under the campaign's alternative convention, which counts one
Lean report's honest gap as a hit, Lean reads 6/12. An earlier tally gave
probes 7/12: it counted one probe cell twice, as the compromised original
and as its fresh replacement; the per-cell ledger gives 6/12 (artifact
script \texttt{blind\_tally.py}); decoy false positives
stand at 16 of the 35 decoy cells run under the strict pre-registered rule
(18 if the two ambiguous wave-1 cells count; an earlier tally's ``34'' and
``20 of 36'' were arithmetic slips), and 13 of the 16 are real,
independently confirmable bugs other than the pair's own defect. All
rates are illustrative at this $n$.

This comparison is assembled from the recorded
waves rather than re-run, and spans one mechanism deviation (waves 5--6
under a different agent-dispatch mechanism than waves 1--4), which we
disclose rather than paper over. The blindness claim
itself, however, does not hold uniformly across waves: a dedicated
transcript leak-check spot-check found that once the session family
grew, the dispatch harness's own cross-session bookkeeping block
disclosed campaign meta-structure (snapshot counts, naming scheme) in
four of the six inspected wave-2 and variant cells --- exposure only, with
every inspected report's substantive findings still tracing to in-snapshot
code, but enough to disqualify those cells under the pilot's own
exposure-is-disqualifying standard. Every subsequent dispatch hardened
its prompt against the block and two spot-checked post-hardening
transcripts show no agent acting on it; all five clean three-arm hits come from waves 2--6, where blindness is
prompt-hardened but not spot-check-complete; only the \#317 hits (probes,
review) predate the exposure. We therefore report the
blindness guarantee as uniform for the pilot and wave~1, and as
prompt-hardened but not spot-check-complete for later waves. The
campaign's fix-generation arm was re-run under the fully sanitized
mechanism after its pilot cells were disqualified on exposure: given
only the sanitized localization, the agent independently re-derived the
concern from the snapshot, applied a one-line fix (decrement the pillar
index before the restart \texttt{continue}, so the failed pillar is
re-solved from a cold start instead of being skipped), demonstrated
defect and fix semantics on a four-scenario control-flow probe with
behavior preservation on failure-free paths, and passed the same
action-based leak-check the audit cells use --- establishing that the
pilot's disqualification was a dispatch-mechanism failure, not a
capability failure, and that blinded fix generation is viable.

\textbf{Live disclosures.} The pattern underlying the campaign's genuine
hits --- a validation guard inconsistent across structurally identical
sibling engines in the same module --- was reused directly (non-blind) to
audit the rest of the pricing-engine tree, and yielded five further
upstream fixes, each independently verified against the live source and
shipped with a regression test that fails pre-fix and passes post-fix:
cash-settled swaption support missing from one short-rate engine but
present in its siblings (\pr{2996}); two finite-difference swaption
engines silently pricing an unsupported settlement convention as if
physically exercised, with no guard at all (\pr{2997}); a spread
restriction on one cap/floor engine that every sibling engine already
operates without, despite relying on the identical pre-adjusted-strike
formula (\pr{2999}); a missing null-payoff guard on one basket engine
present on its N-dimensional sibling, closing a latent null-dereference
(\pr{3000}); and an early-exercise convention flag checked by every other
closed-form American engine but silently ignored by two that share one
code path (\pr{3001}).

\textbf{Upstream tally (as of 2026-12-05).} Twelve of our QuantLib pull requests
are merged: the five above, \pr{3073}, \pr{3021}, and five others (\pr{2976},
\pr{3005}, \pr{3069}, \pr{3072}, \pr{3097}); five are open (\pr{3107},
\pr{3119}, \pr{3142}, \pr{3148}, and \pr{3154}, the last filed on 2026-12-01 and
outside this paper's item set); three were closed unmerged, as already fixed
or superseded. We also raised eleven issues, of which
ten are closed, each with a merged fix, and one is open. One of the ten
(\#3019, the small-volatility divergence of three Heston engines) was fixed
by our \pr{3021}. Nine were fixed by other contributors' merged
pull requests, not ours: \#3018 (Le Floc'h--Kennedy singularities; our \pr{3020}
was closed as already fixed by \pr{3045}), \#3091 (\pr{3095}; our \pr{3092} was
closed unmerged), \#2991 (\pr{3008}), \#2990 (\pr{3010}), \#2989 (\pr{2993}),
\#2988 (\pr{3017}), \#2987 (\pr{2998}), \#3098 (BiCGstab, \pr{3132},
closed on 2026-12-01) and \#3071 (forward-starting protection in two credit engines, closed on 2026-12-03 by \pr{3076}). The one open issue, \#3106 (Heston
characteristic functions), has no merged
fix; a competing pull request by another contributor is open for it (\pr{3123}). Pull requests of ours that sit
only on a fork as preview pull requests, such as the later items below, are not
upstream and are not counted.

\section{Two deployment modes}\label{sec:modes}

The audit program above ran in two modes, which this paper's evidence base
spans end to end and which we state explicitly. \textbf{Mode A ---
retrospective audit} of an existing implementation: census the historical
fixes, classify them into defect species, compile each species into a scan
recipe, run the recipe against the live tree, prove each finding's claimed correct value in a proof assistant, as a
statement about the formula, not the code, and disclose upstream. The
evidence assembled across this paper supports the mode at every link: 29.4\%
of real historical defects are spec-catchable (Table~\ref{tab:headline}),
14 of the 30 live findings require an oracle beyond what any fuzzer
supplies (the census paper's oracle-yield table \cite{p1census}),
and the blinded formal loop
localizes defects at the rates reported in
Section~\ref{sec:discovery}.

\textbf{Mode B --- prospective
proof-companion development} of an implementation change: the change ships
with a machine-checked theorem that states, under named hypotheses, the
value, limit or bound the change claims to meet; the code and the theorem
are stated separately, and the submission discloses what the theorem does
not cover. We call the Lean artifact a companion, not a guide: the order of
work varied (Table~\ref{tab:pairs}), and in none of the items can we
document a Lean proof driving the C++ (in two items the Lean commit
precedes the engine commit, by 77 and 9 minutes, in the same session;
nothing shows that it drove the code). (The two names differ on purpose:
in Mode A the specification does guide the search, localizing defects before
any proof is written; in Mode B the theorem accompanies the change.)

Nine
items ran end to end, eight of them with a Lean companion: a
Heston zero-maturity module (the transform profile degenerates to the
point-mass moment-generating function; the European price collapses to the
undiscounted payoff) filed with the corresponding engine fix
(\pr{3073}; the engine fix merged within five days of filing, after one review
request, while the library's maintainer
first held the Lean module: its headline theorem removed a
nonvanishing-denominator guard by evaluating a division by zero to zero,
so the zero-maturity value at one parameter corner was a junk value
$\log(0/0)$ given a financial meaning. He then merged it and reworked it
himself onto the library's existing objects: the zero-maturity statement
now lives in the library as an instance of its terminal-value theorem
under the guard, and our separate module file is gone; formal-mathfin
PR~\#501, merged 2026-11-20). This pair ran
fix first rather than specification first: the defect came from the
retrospective audit, the engine fix was built on the intrinsic-value
bound, and the Lean module was filed a day later, so the Lean artifact
neither found the bug nor drove the fix. What the pair does show is that the
two halves were checked against different bars and each check caught a
defect the other could not: a stale counter left by an early return in the
engine, and a junk value at a parameter corner in the Lean theorem.

The
second case study was a Nelson--Siegel~\cite{nelsonsiegel1987} zero-decay module (the loading tends to
1, the zero rate to $c_0 + c_1$, the Svensson~\cite{svensson1994} second term to $0$ ---
with the defect values a denominator-epsilon guard produces recorded as
companion theorems) filed with its guarded-limit fix (\pr{3097}, merged
2026-11-20); the module merged
upstream (formal-mathfin PR~\#502, merged 2026-11-19) and the maintainer
removed the separate module file on merge, the library carrying the
reworked statements, as with the Heston module.

The third pair fills a gap rather
than fixing a defect: \ql{} has no exact spread-option pricer at a nonzero
strike under any model (every spread engine assumes lognormal forwards),
while in the normal model the spread is itself normal. The Lean module
proves the difference reduction and the stop-loss transform of a general
Gaussian law, so the expected two-asset payoff collapses to the single-asset
Bachelier expression at variance $\sigma_1^2+\sigma_2^2-2\rho\sigma_1\sigma_2$
(any strike sign); the engine implements the discounted form of that
expression (engine \pr{3119}, open as of 2026-12-05; Lean module
formal-mathfin PR~\#515, merged 2026-11-19). The library's maintainer
reshaped the module on merge: the
general stop-loss lemmas moved into the shared Gaussian-moments file, and a
scope note states that the theorems are expectations under a driving
measure, not prices on a two-asset market (the library's Bachelier market
has one traded asset).

Overhead
across the first two, estimated at the time and not separately recorded: roughly 3M tokens of
proof-assistant work per companion module. We did not
measure the cost of the numerical test cases such a module might replace, so
we claim no comparison; what a companion adds is a statement of exactly what
is proved rather than what is exercised.

The third pair cost more effort. A mutation harness over the test (99
mutants) found test gaps, and the engine had a genuine defect (a maturity before the
curve's reference date gave a negative variance and a NaN price that the
underlying formula's own check does not catch). Tests that would pass without
the code they claim to test are exposed at once by a mutation check, which
we now require.

The proof-assistant side hit one gate the prose does not
anticipate: the library's own structural ratchet rejected the module until
two theorems tied its hypothesis bundle to the existing single-name
Bachelier results.

A
fourth pair again fills a gap: \ql{} has a variance swap but no volatility
swap (engine \pr{3107}, open as of 2026-12-05; Lean module formal-mathfin
PR~\#525, merged 2026-11-19). The task brief's named source formula could not be verified in any
primary source on hand, so we did not use it; the pair instead states the
one assumption outright --- the realized variance is lognormal with the
variance-swap strike as its mean and a user-supplied log-volatility $s$ ---
and proves the consequence in Lean: the fair volatility strike is
$\sqrt{K}\,e^{-s^2/8}$, strictly below the square root of the variance
strike, and the swap's value under a deterministic discount factor is that
factor times the payoff at the fair strike (on merge the maintainer restated this
last theorem as an expectation with a deterministic discount factor, not a
contract value, dropping our forward-measure phrasing; on 2026-11-19 he
restored a forward-measure theorem, \texttt{volSwapValue\_forwardMeasure},
in a more general form: a stochastic bank account, the value being the bond
price times the payoff at the fair strike, as in release v2.1.0). The result is conditional on that assumption, which is a
hypothesis of the theorem and a stated limit of the engine; it is not a
replication of any named paper.

On the Lean side, a lemma of ours duplicated an existing one in another module;
importing the existing one tripped the library's layer ratchet, so the identity
was generalized into its own small module and the old lemma removed. The
library's own ratchets had also rejected the module twice: first for sitting on
no blueprint node, then for a corpus import that attributed a citation to a
module that does not cite it. The first was closed by a theorem that makes
the module's statement depend on the existing forward-measure result. Two
errors were found only by a whole-repository search: a stale lemma name in an
unrelated benchmark's scope text, and a benchmark description naming the wrong
strike.

A fifth pair began with a premise that did not survive reading. The task brief
proposed a convexity adjustment for the compounded overnight-rate caplet; the
cited literature (Willems \cite{willems2020}; Lyashenko and Mercurio
\cite{lyashenkomercurio2019}) shows that the compounded
rate is already a martingale under the accrual-end forward measure, so the
Black forward is exact and nothing remains to decompose on the mean. The
effect of compounding is on the variance, through a damping of the
volatility inside the accrual period, and \ql{}'s experimental pricer
already hard-codes the linear case.

With the author's approval the pair was
re-scoped to a damping exponent $q$ in the variance time: the engine change,
and a Lean module proving the integral of the squared damping, the bounds
and monotonicity of the effective time in $q$, and the caplet as a Black
price at that variance, with the lognormal law of the compounded rate a
hypothesis, not derived. The strongest finding came at the first step, from
primary sources. The Lean module merged upstream
(formal-mathfin PR~\#523, where the library's maintainer added a
positivity lemma for the effective time); the engine has not been filed upstream.
A sixth pair again fills a gap: \ql{}'s barrier engines monitor continuously, and
none corrects for a finite number of monitoring dates. The engine applies the
Broadie--Glasserman--Kou shift \cite{bgk1997}, moving the barrier away from spot by
$e^{\pm\beta\sigma\sqrt{\Delta t}}$ with $\beta=-\zeta(1/2)/\sqrt{2\pi}$, and
delegates to the continuous engine; it also decides exactly the shapes that are
settled at maturity, which makes the price discontinuous in the strike at the
barrier. The Lean module is deliberately a reduced core: it proves exact
scaling identities on the Black--Scholes price, the image form of the
continuous down-and-out call, the shifted-barrier expression with its
continuity in the barrier and its many-dates limit, and records the
parameter corners where a division by zero would have made a statement true
by accident as named junk lemmas rather than prices. The reflection step,
$\beta$, and the accuracy of the shift are not derived. We could not open the
original paper, only its abstract, which gives the shift with
$\beta\approx0.5826$; the closed form of $\beta$ and the statement follow
Howison and Steinberg's restatement \cite{howisonsteinberg2007} (read in
its 2005 preprint), which says the result as stated is accurate only to
$O(\sigma\sqrt{T/N})$, and we quote no stronger rate and no theorem number.

A mutation harness over the tests found five sensitivity gaps
(a seed-lucky Monte Carlo case, missing short-maturity, large-volatility,
zero-volatility and volatility-clock rows, half-asserted error messages),
all fixed. The Lean module's hypotheses were reversed twice
before the junk-value rule settled them at named corner lemmas. Errors we
introduced and corrected along the way: a wrong paper title, the working
paper mistaken for its published sequel, and a wrong locator. The engine has not been filed
upstream; the Lean branch was merged as formal-mathfin PR~\#558
(2026-11-25).

A seventh item, completing the cliquet family, is the first we built without any
maintainer discussion. The instrument had cap and floor fields that no public
path set and that the engines refused; a 2017 attempt had stalled on four
design questions. We answered them ourselves at the top of the pull request
(clamp the option's own period payoff, keep per-period payment, keep refusing
accrued coupon and last fixing, document the two notional conventions) and
limited the change to local floors and caps, which price in closed form as a
floor plus a long and a short option. No Lean companion was written: the clamp
identity alone is a few lines over the reals and would be a thin wrapper, and
the genuine reduction has no customer. A mutation harness found two weaknesses
in our own tests, one of which we then fixed with a smile test; our first
numerical reference was itself wrong on two cases while the engine was right.
Our documentation also carried a unit mistake, which we fixed. The change
has not been filed upstream.

An eighth pair, the arithmetic average-strike Asian option, is the one whose
planned method failed its premise. \ql{} prices this contract only by Monte
Carlo. The task brief proposed treating the terminal price and the average as
jointly lognormal with their exact first moments and covariance and pricing the
result with Margrabe's formula \cite{margrabe1978}; a thirty-line Monte Carlo placed next to the
formula showed it biased low (about $-0.5\%$ at 20\% volatility, $-1.6\%$ at
40\%, $-6\%$ at 80\%, ten fixings), and no primary source for it could be
found, so we stopped and asked. The method we built instead conditions on one
Gaussian variable (the log of the terminal price minus the mean log fixing) and
applies Jensen's inequality to the conditional expectation, as Rogers and
Shi \cite{rogersshi1995} do for continuously averaged fixed- and
floating-strike options (we read their bound as restated in Thompson's
working paper \cite{thompson2002asian}; the original was not accessible);
the discrete-fixing form is derived here. The result is a lower bound, exact for one fixing, whose measured
shortfall against a Sobol Monte Carlo reference is at most $0.013\%$,
$0.044\%$ and $0.173\%$ at 20, 40 and 80\% volatility on the tested grid; we
claim no accuracy beyond that grid. The Lean side is a reduced core: the
Gaussian closed form and the Jensen step are proved, the bound is conditional on
the conditional-mean identification, which is a hypothesis, and the one-fixing
case ties it to the library's Black--Scholes price.

Defects we fixed in the engine before filing: silent wrong values at absurd
volatilities, a time-origin test that did not test the origin, untested
refusals, and two rounded-down accuracy figures. In the Lean module we removed a
duplicate of an existing library lemma, a redundant hypothesis and two unused
thin wrappers. A parity test, which passes for any root, could not have caught a
wrong root; value checks at deep moneyness did. Neither
\ql{}-side half has been filed upstream; the Lean module merged as part of
formal-mathfin PR~\#583 (2026-11-25).

A ninth pair is the library's first stochastic inflation model, the
Jarrow--Yildirim model \cite{jarrowyildirim2003}, a three-factor Gaussian
Heath--Jarrow--Morton model, here in its Hull--White short-rate form:
nominal and real short rates and a lognormal price index driven by a third
Brownian motion. \ql{} has the
inflation curves, indexes and coupon pricers but no model of the index.
The task brief misdescribed the model twice, as a CIR model and with the
wrong journal; the model is Gaussian and the paper is in the
\emph{Journal of Financial and Quantitative Analysis}, and we corrected both
before building. We did not read the original paper, which is paywalled (its bibliographic
data and abstract were checked: a three-factor model fitted to the index and
the real and nominal curves, and call options on the index); the
model form follows Brigo--Mercurio's chapter~15 \cite{brigomercurio2006},
a later paper that restates the three stochastic differential equations, and
Bagaria's chapter~17 \cite{bagaria2026}. The
engine-side class prices the zero-coupon inflation option in closed form, as
the nominal bond times a Black price on the forward index with the total
variance of its logarithm under the forward measure, and gives the
year-on-year forward with its convexity adjustment as a Gaussian
bond-ratio expectation. The Lean module is a reduced core with the
structure of the earlier pairs: the three-factor variance integrand is
nonnegative exactly when the correlation matrix is positive semidefinite
(the determinant alone does not suffice, and neither does pairwise
$|\rho|\le1$); the zero-coupon caplet equals the Black formula given the
lognormal law of the index under the forward measure and the pricing of the
index-linked bond on the real curve; and the year-on-year payment equals the
bond-ratio expectation given the forward-index martingale property and the
Hull--White reconstitution form of the bond ratio. All four of those are
hypotheses of the theorems, not derived; the stochastic-differential-equation
derivation of the variance and of the real-rate drift shift is not claimed.

In the engine's tests two gaps were closed: a code path that no assertion
reached, and a tolerance that measured the exponential's round trip instead of
the model. The Lean module needed many corrections, because we kept
finding real but small errors in prose we had just written: a wrong
claim that the nominal--real correlation equals the model's only when the
mean-reversion speeds agree (it also does at zero correlation), an index
called a geometric Brownian motion when its drift is stochastic, a
log-drift that was the proportional drift, and a description that credited
a stated result to a theorem that proves only its consequence. Two further
problems were structural: a hand-written Gaussian-expectation chain that
duplicated an existing library lemma (replaced), and
the repository's own README claims test, added to the main branch while the
branch was in progress, which failed on the merged tree because the module
raised the corpus counts. The module carries one hypothesis, a
probability-measure assumption inherited from the reused caplet theorem and not
needed by the statement, which we disclosed and left.

The \ql{}-side halves have not
been filed upstream; the combined Lean branch (this module with the Asian
one) merged as formal-mathfin PR~\#583 (2026-11-25).

\textbf{Item set and cut-off.} The nine items of Table~\ref{tab:pairs} are
the paired items completed by 2026-11-30; the later items below
are reported as process evidence, not counted among them. Pairs completed after that date,
among them one whose engine pull request \pr{3154} was filed on 2026-12-01,
are outside this paper, and its statements about each pair describe the
version merged or filed by 2026-11-30 (for the Asian pair, the merged
\#583).

\textbf{Later items, as process evidence.} Two further items ran after the
nine of Table~\ref{tab:pairs} and are not in it; we report them because each
tests a claim of the method on a case where the premise was wrong or the
companion was not worth building. \emph{An SVI right-wing guard}, the with-companion arm of the pilot
control study described below (by coin flip), is the first item whose
order of work is documented as specification first: the
executable property checks (an accepted/rejected table over the right-wing
slope, and a call-price tail check against an independent evaluation) were
written before any change to the header, and six of their assertions
failed on unmodified master as predicted (a seventh failure was an error in
our own test). No Lean module was written: the library already proves that the call
tail vanishes exactly when the right slope is below 2 (the bound of Lee's
moment formula \cite{lee2004}, restated for SVI by Gatheral and Jacquier \cite{gatheraljacquier2014}; both
cited as the library's header cites them, not opened), so every statement at
the guard was a composition of existing theorems. The companion would have
supplied the diagnosis, which the scoping step already had, and nothing about the
fix's real content, the reparametrization range, the optimizer seed and the
fixed-parameter combinations, where the fix's remaining risk lay. Two
harness runs of twelve mutants each were made (one survivor, closed by an
added row).

The left wing was unguarded too, and the left-wing bound that followed was
also specification first (35 of 664 assertions failed on the unchanged head
before the fix; the first harness killed 24 of 24 mutants, and of 44 further
mutants, 9 survived, 5 of them closed by added tests). Testing the density
showed that the bound as first written admitted a left slope of exactly 2 as
consistent with Lee's formula, but at that slope the far-left density is
negative for ordinary parameters (a put butterfly test shows it), so the bound
was made strict. Both wing bounds are necessary conditions only, and accepted
parameters can still have a negative density; the changes add no butterfly
check and say so.

\emph{A CEV drifted-asset repair} began from a premise we later withdrew: a
Monte Carlo comparison seemed to show the closed-form engine wrong by 13--16\%
near $\beta=1$, but the discrepancy was a forward-versus-spot convention
mismatch, and the library's values equal the Black value at the forward
reading exactly. What remained was a raw exception near one, and a real
semantic question: the repair would change
the meaning of the initial value for nonzero rates, so it ships as separate
engines (an analytic one and a finite-difference one) and leaves the existing
engines byte-identical, as two stacked changes. Mutation harnesses killed 13 of 14
and 12 of 17 mutants, with the survivors accepted and recorded. The
single-tree version that preceded the split gave garbage prices from the
finite-difference engine at its default grid for long maturities, and for
negative rates, all fixed.

A fuzz comparison against an independent reference (3000 configurations) found
two low-severity discrepancies and nothing worse. We also met a separate defect in an unchanged
library class (the existing finite-difference CEV engine's mesher produces a
NaN non-centrality parameter on ordinary inputs), which is left for its own
change. The CEV changes (the two engines and a separate guard for the raw
exception) are fork preview pull requests, not filed upstream. No Lean companion accompanies these engines.

The same scope check stopped a companion once more, on an engine an
outside contributor proposed to the library, where every candidate theorem
was a one-line composition of existing lemmas.

\medskip\noindent\textbf{What a companion is and is not.} The theorems are
statements over the real numbers about the model, with the modelling
hypotheses named. They do not cover floating-point behaviour (the cancellation
near correlation one in the Bachelier engine is invisible to a statement over
the reals), early returns, input validation, observer wiring or build-system
registration, and nothing mechanical links a Lean statement to the C++: the
link is a human reading. Those are the defect kinds that tests, not
theorems, have to catch. The
premise errors (the volatility-swap formula, the overnight-convexity premise,
the Margrabe bias, and the source misdescriptions in the barrier and
Jarrow--Yildirim task briefs) were caught by reading primary sources or running
Monte Carlo, not by Lean.

What the Lean side added is disclosure discipline:
hypotheses stated as hypotheses, junk values (a theorem that is true only
because a division by zero evaluates to zero) named instead of priced, and
statements that hold for either sign of the strike. Only 4.0\% of the
historical defects needed a non-trivial derivation
(Table~\ref{tab:headline}), so the companions address a narrow slice, not the
bulk of defects.

The library's maintainer merged the first five companion pull
requests (\#501, \#502, \#515, \#523, \#525) and then reworked them:
the Heston and Nelson--Siegel modules were deleted, the latter replaced by a
theorem of his own on the library's parameterization and the former by a
restatement of an existing theorem with the guard added back. Counted by
declaration under one rule, 47 were filed in the five pull requests (every
theorem, lemma, definition and structure that a pull request added under
\texttt{MathFin/}, private ones included). Against release v2.1.0, 29 stand as
filed (same file, same statement after whitespace normalisation, docstrings and proofs
ignored), 1 keeps its name with a restated statement, 3 were relocated with the
statement unchanged onto library objects, and 14 were dropped (10 of them with the
two deleted modules); the maintainer added 5 declarations in their place or beside them. By
pull request, filed and standing as filed: \#501 3 and 0, \#502 7 and 0, \#515 12 and 8,
\#523 13 and 12, \#525 12 and 9. The count is rebuilt from the git history of the library
(the filed heads against the release;
\texttt{memos/pairs-order-of-work-and-as-merged.md}) and is not tabulated for the later
companion pull requests \#558 and \#583.

The nine
items have no control arm. A pilot control study began after them
(Table~\ref{tab:pilot}): each new topic was assigned by coin flip, before
any code, to a without-companion arm (A) or a with-companion arm (B), with the
same procedure in both. Eight topics were assigned; one (B) stopped after its
scoping step because the instrument it would add was already priceable.
One assignment is not randomized: in one group of three flips all three
gave arm A, and the compound-option topic was then moved to arm B after its
scoping memo had been read, because it was the only one of the three with a
non-trivial theorem to prove, so that topic's arm is confounded with topic
choice.

That leaves four topics without a companion and three assigned to the companion
arm, two of them with a module built (one of those not randomized). Read side by side, the table shows no engine defect
found by a companion in any of the three arm-B topics: on the SVI guard the
theorem already existed and the companion added nothing that landed; on the
premium-adjusted delta the module corrected the pull
request's account of the old failure, not the engine; on the compound option
the module is a reduced core and no engine defect is recorded against it.
The engine defects in both arms were found by the scoping step and by
specification-first tests; the harnesses found test gaps. On the compound
option the Lean module cost about 0.28M tokens to build; the engine's build ran
in the unmetered main session. With three or four topics per arm and one non-randomized assignment,
the pilot describes items; it cannot estimate an effect of the companion, and
we report none.

\textbf{Mutation gaps.} Across the seven pilot topics,
the harnesses ran 108 mutants on the final designs and 18 survived at
least once (a mutant counts if it survived any harness run on the final
design, including on an earlier head of it; the chooser's three guard-removal
mutants, whose guards were deleted before the final design, and the
unnumbered equivalent-mutant note in the premium-adjusted delta are in
neither count): 6 were then killed by added tests, 2 went with code that was
removed or simplified, and 10 were accepted as equivalent or out of scope
(one, in the jump-diffusion cap, after a 3000-configuration probe). The cost of running the
harnesses themselves, and the main session's own tokens, were never
metered.

A replication check on the Mode-A loop ran its Lean arm on a lower tier of
the same model family across three known defects: two localized outright
and the third reached with a hedged verdict, at a fraction of the token
cost, with unchanged proof discipline --- the workflow's localization
power survives a capability reduction in the model seat, while verdict
confidence is the tier-sensitive part.

\begin{table*}[!t]
\centering\small
\caption{The nine items in the order of this subsection, with the order of
work as far as the project's records document it and what each Lean module
certifies, and the upstream state of each half, re-checked on 2026-12-05. Order
from commit times, which record when work was committed, not when it was
thought out: within one session no order of reasoning is recoverable.
None of these nine is documented as specification first; the later SVI
item is.}\label{tab:pairs}
\begin{tabular}{@{}>{\raggedright\arraybackslash}p{2.2cm}>{\raggedright\arraybackslash}p{3.6cm}>{\raggedright\arraybackslash}p{3.6cm}>{\raggedright\arraybackslash}p{2.6cm}>{\raggedright\arraybackslash}p{2.9cm}@{}}
\toprule
Item & Order of work (documented) & What the Lean module states & Where the target came from & Upstream: \ql{} engine / Lean \\
\midrule
Heston zero maturity & fix first: audit, then the C++ fix, the Lean file a day later & an instance of an existing library theorem, under a guard & retrospective audit & \#3073 merged / \#501 merged \\
Nelson--Siegel decay & fix first: audit, the C++ fix, the Lean file nine days later & limit theorems, with the guard's junk values as companion theorems & retrospective audit & \#3097 merged / \#502 merged \\
Bachelier spread & gap fill; one session, the Lean commit 77 minutes before the engine commit & reduction to the single-asset formula & gap in the library & \#3119 open / \#515 merged \\
Volatility swap & gap fill; the assumption chosen first, then one session, commits 3 minutes apart & conditional on a lognormal realized variance & source formula unverifiable & \#3107 open / \#525 merged \\
Overnight damping & gap fill, re-scoped; one session, commits 5 minutes apart & conditional on the lognormal law of the compounded rate & premise corrected by primary sources & fork preview only / \#523 merged \\
Discrete barrier & gap fill; one session, commits 19 seconds apart & reduced core: reflection step, $\beta$ and accuracy not derived & gap in the library & fork preview only / \#558 merged \\
Cliquet floors and caps & gap fill; no Lean companion (a thin wrapper) & none & design questions answered in the pull request & fork preview only / none \\
Asian average strike & gap fill; method fixed first by Monte Carlo, then one session, the Lean commit 9 minutes before the engine commit & reduced core, with the conditional-mean identification a hypothesis & Monte Carlo & fork preview only / \#583 merged \\
Jarrow--Yildirim & gap fill; one session, commits 2.5 minutes apart & reduced core, four named hypotheses & gap in the library & fork preview only / \#583 merged \\
\bottomrule
\end{tabular}
\end{table*}

\begin{table*}[!t]
\centering\footnotesize
\caption{The pilot control study, 2026-11-25 to 11-29, by topic. Arm A:
engine, tests and mutation harness, no Lean; arm B: the same plus a
Lean companion. Mutants on
the final design, survivors in brackets. Every
finished topic is a fork preview pull request (on the author's QuantLib fork, \#26--\#32);
only one, the chooser tolerance (\#29), has also been filed upstream, as
\pr{3148} (2026-11-27, open). Descriptive only: N is seven.}
\label{tab:pilot}
\begin{tabularx}{\textwidth}{@{}>{\raggedright}p{2.6cm}>{\raggedright}p{2.4cm}>{\raggedright}p{4.2cm}>{\raggedright}X>{\raggedright\arraybackslash}p{2.6cm}@{}}
\toprule
Topic & Arm (how) & What the companion added & Defects, by where found & Mutants\\
\midrule
One-touch analytics & B (flip) & --- & stopped after scoping: the price was already reachable & --- \\
GJR-GARCH carry and cache & A (flip) & n/a & scoping: carry defect, stale cache, NaN corners; own errors 3; harness 1 test gap & 15 (5 accepted) \\
Hull--White convexity bias & A (flip) & n/a & scoping: a narrow-corner precision defect & 12 (0) \\
Chooser critical-value tolerance & A (flip) & n/a & own errors 4 & 10 (3 accepted, 1 removed with dead code) \\
Jump-diffusion iteration cap & A (flip) & n/a & spec 9 failures; reference grid: a silent zero price; own errors 5 & 11 (1 accepted) \\
Compound option & B (flip gave A; moved after scoping) & reduced core: forward-variance correlation, no-root bound; no engine defect recorded against it & scoping: both premises ($-8\%$ to $-56\%$); own errors 3 & 20 (1 accepted) \\
SVI right-wing guard & B (flip) & nothing landed: the theorem already existed & spec 7 failures (one our test's error); own errors 6 & 24 (1 removed with simplified code) \\
Premium-adjusted delta & B (flip) & new module; it corrected the PR's account of the old failure; no engine defect & spec 31 failures; own errors 5 & 16 (0) \\
\bottomrule
\end{tabularx}
\end{table*}

\textbf{Later formal-mathfin pull requests.} Eight further pull requests were completed in the last days of
the record: \#588 (the Kyle equilibrium), \#644 (exact-factor
arbitrage pricing), \#649 (implied correlation and dispersion), \#653
(existence of the implied volatility, and bisection in straddle form), \#657
(gamma swaps), \#658 (Monte Carlo Greeks and the Euler step), \#660
(correlated binomial trees) and \#662 (bracketed iteration with a Newton
proposal). All eight were merged on 2026-12-02; a ninth, \#645 (the order on contract
values), was withdrawn as a thin wrapper.

\section{How to run an item: agent setup, prompts and process}\label{sec:method}

This section is for a maintainer or researcher who wants to repeat one
proof-companion item. It describes what was done for the nine paired items,
the pilot control study and the \texttt{formal-mathfin} runs of this paper, and
says where a step was manual, improvised or not recorded. It is a
description of one author's practice with agents, not a validated protocol
(limits at the end). Rule numbers refer to the workspace rule file, quoted in
the artifact (\texttt{prompts/method/}); the prompts are in
Appendix~\ref{app:prompts} and, in full, in the artifact, whose index marks
each prompt as verbatim, reconstructed or not recorded.

\subsection{Roles and models}

\begin{table}[t]
\centering\footnotesize
\caption{Roles, the model family that filled each, and where it is recorded.
``Not recorded'' means the dispatch text or model version was not kept.}\label{tab:roles}
\begin{tabularx}{\columnwidth}{@{}>{\raggedright}p{1.55cm}>{\raggedright}X>{\raggedright\arraybackslash}p{2.35cm}@{}}
\toprule
Role & What it does & Model \\
\midrule
Author & chooses topics, decides arms, approves every upstream filing & human \\
Orchestrator & one Claude Code session per item; holds the plan, dispatches subagents, commits & Claude Sonnet~5.5 (pilot); earlier items Claude, version in the pair memo where recorded \\
Explorer & read-only E-pass: reproduces the premise, inventories names; output is a memo & Lean items of 2026-10: GLM-5.3-Flash; QuantLib items: not recorded \\
Spec writer & the orchestrator or builder writes the SPEC stage into the run memo before the fix & as orchestrator \\
Builder & C++ engine and tests; Lean module; fixes & Claude (pilot: Sonnet~5.5); early Lean builds GLM-5.3; unattended Lean runs: attribution lines name GLM-5.3-Flash \\
Mutation harness & not a tool: the builder writes single-line mutants by hand, rebuilds, counts survivors; two merge-time checkers (assertion weakening, lost tests) are scripts & --- \\
\bottomrule
\end{tabularx}
\end{table}

Exact model versions were not always logged. The pilot is the exception: the
subagent transcripts carry a model field, and the attributions of
Table~\ref{tab:roles} for it come from it. For the early Lean items the routing plan
(\texttt{docs/ROUTING.md}, artifact) is the record: E-explore on a cheap
model, S-specify by the orchestrator, B-build on the stronger model, V-verify
by the orchestrator against the contract names; model switches were manual,
so passes were batched. For the later items no routing plan exists: the
orchestrator's own model was the default.

\subsection{Setup}

\textbf{Code.} For \ql{}: a clone whose \texttt{origin} is the upstream repository (the author's fork is the
\texttt{fork} remote, the only one pushed to), one scratch worktree per
item cut from a recorded \texttt{origin/master} commit (the commit is in the
run memo's header), a release build with \texttt{ccache} and Ninja, the test
suite enabled, one build at a time, run in the background with an explicit
exit-code file, because a piped \texttt{tail} masked a failed build once.
For Lean: the \texttt{formal-mathfin} clone and its own rules, whose first
rule is one Lean-loaded process locally and never a local image build; the
evidence for a Lean module is the hosted ledger sweep and build on the fork,
because the local daemon cannot start on this host. 

\textbf{Rights.} Builders
commit by explicit file path (never \texttt{git add -A}, since other sessions
commit in the same repository), with additive commits, and push to the
\texttt{fork} remote only. For \ql{} the pilot briefs forbid any filing; the
author files. For \texttt{formal-mathfin} the unattended-run
procedure lets the run open the pull request itself, under a standing
authorization the author gave on 2026-11-23, and writes nothing else on
GitHub. No agent comments, reviews or edits anything at either upstream.

\textbf{State.} Work survives interruptions through files, not sessions: a run
log and an E-pass memo per topic, one run memo per topic that every stage
appends to (spec, mutation record, tokens, the resume point), parked pull-request bodies
(\texttt{qlib-pr-body-*.md}) until a filing slot is free, and, for the early
build queue, a queue file that stores each in-flight prompt verbatim with a
resume addendum. Commit at every milestone. Scratch worktrees and briefs under
\texttt{/tmp} do not survive: the filesystem is tmpfs and a restart on
2026-12-01 wiped them.

\subsection{Prompts}

Appendix~\ref{app:prompts} prints the representative briefs. They begin by
naming the rule files to read: the workspace rules and the target repository's
own rules (upstream \texttt{AGENTS.md} sections 3.1--3.8, 5.2 and 6 for \ql{};
\texttt{CONTRIBUTING.md} sections 1--8 for \texttt{formal-mathfin}).
Found verbatim: the builder briefs and the fix briefs. Not
recorded: the dispatch text of the \ql{} explorer passes.
There is no separate spec-first prompt; the property check is written in the
SPEC stage of the builder brief under rule~26.

\subsection{Procedure}

The order below is the order of the pilot briefs; items before the pilot
followed it less strictly, and the table of Section~\ref{sec:modes} records which
order each actually followed.

\begin{enumerate}\itemsep0pt
\item \textbf{Pick the target and check that it is free.} Choose a limit or bound
  from a scan ledger or a documented defect. Search open pull requests and issues
  at the library first: third-party pull requests pre-empted our own fixes for
  issues \#3091 (by \pr{3095}) and \#3098, and the pilot protocol therefore says to check
  open pull requests first. For Lean-only runs the claim check
  stops the run if the issue is closed, assigned, delivered by an open pull request,
  or already on \texttt{main}.
\item \textbf{Step 0: premise check, run not read.} Reproduce the gap or defect
  with a quick program before any spec: an E-pass runs drivers against the
  built library and reports the premise as holding, holding with a correction,
  or failing. Examples in the record: the GJR-GARCH E-pass reproduced both shortlisted
  defects (one with a correction) and found a third, a stale cache; a probe showed that a ``second
  carry defect'' was an artefact of comparing two different drifts. If the premise
  fails or a new defect appears, stop and report.
\item \textbf{Write the specification-level property first.} Author the test or Monte
  Carlo check that asserts the property, run it on the unmodified head, and record
  the failure with the predicted wrong values (rule~26, from 2026-11-25). Only the
  SVI item is documented as done in this order; the nine paired items were fix-first,
  audit-first or one-session, and the pair memo says which. If the order was
  otherwise, state the true order in the memo.
\item \textbf{Fix and test.} Make the smallest change; write tests strongest-first
  (exact invariants before Monte Carlo); put the upstream conventions in the brief
  (AAD rules, line length, comment wording).
\item \textbf{Mutation-test every new assertion.} Break the
  engine in one line at a time (drop a factor, flip a comparison, remove a guard),
  rebuild, confirm each mutant fails some test, and record survivors with a reason
  (equivalent mutant, unreachable, accuracy-only). The Asian item ran 86 mutants, 72
  killed.
\item \textbf{Lean companion, where there is one.} State the theorem under named
  hypotheses; label the module \texttt{reduced\_core} and say what is not derived when
  the headline is only an identity on a transcribed closed form; disclose junk values
  and hypotheses as such; grep the whole library before writing any lemma and match
  the source's printed form; check the axioms (the standard three, no \texttt{sorry});
  read each docstring and corpus description against the statement; let the hosted
  ledger sweep and build be the evidence. Nothing mechanical links the statement to the C++: a person
  reads both.
\item \textbf{Integration build.} Merge the branch into the
  standing integration branch (never push a raw merge), rebuild, and run the full
  suite and the lost-test and weakened-assertion checkers. A finding there is fixed on
  both branches.
\item \textbf{File.} For \ql{}: open a fork preview pull request first; file at
  the upstream only when an open-pull-request slot is free (the cap is a count, about
  five, not a delay) and the author says so. For \texttt{formal-mathfin}: open
  directly from the fork branch, with the corpus's cadence gate closed if the corpus growth trips it. Wording rules the maintainers asked
  for: no comment narrating the fix's history; edge-case blocks of more than a few
  lines in a named helper; early returns keep counters consistent; no settings-restore
  guard in a test; no workspace-internal label, no ``cross-checked against
  QuantLib'', no comparative remark about a library's gap, and no bare
  \texttt{\#NN} in a commit subject.
\item \textbf{Measure the cost.} Record tokens per session from the
  transcript's usage fields; the main session's tokens were not metered for the
  later items. Record your own errors found before filing.
\end{enumerate}

\subsection{Before you start, and what went wrong}

\textbf{Checklist.} (1)~A library fork and a pinned base commit; the library's own
agent rules file read by the builder. (2)~A build that you can run in
the background with a recorded exit code; a rule for how many builds run at once.
(3)~A Lean toolchain, the library clone, and a hosted way to run its checks if the
local host cannot. (4)~One run memo per item and a place for state that is not
\texttt{/tmp}. (5)~Explicit-path commits, no
agent filing rights you have not granted in writing. (6)~A way to count tokens
from transcripts before the first run.

\textbf{What went wrong, and the fix adopted.}
\begin{itemize}\itemsep0pt
\item \emph{A conclusion that a green suite cannot see.} A merge of two branches took
  one side's test file and silently dropped an 87-line regression test. Fix: a
  lost-test checker run after every merge into the integration branch, plus a
  weakened-assertion checker.
\item \emph{A merge driver dropped ledger rows.} Merging a Lean topic into the
  integration branch dropped 356 rows of the verification ledger (the driver drops
  rows whose input hashes differ on both sides); the tests failed on exactly those
  rows. Fix: read the merge facts first, and let the next hosted sweep at full scope
  restore them.
\item \emph{A malformed mutant read as a kill.} A first mutant failed to build and the
  stale binary reported green. Fix: rebuild and check the build exit code before
  reading test output.
\item \emph{A piped command hid a build failure.} Fix: exit-code files.
\item \emph{A proof that did not constrain the behaviour that mattered.} The
  campaign's first verdict on one pull request proved its limits over the reals and
  passed it while floating-point cancellation was live; every formal verdict is now
  paired with an executable probe.
\item \emph{Provenance claims that outran the source.} The Asian item's code,
  tests and pull-request body disagreed on provenance at first; a
  brief of the same period says not to cite a source while it is unread.
\item \emph{Dispatch harness leaks and lost records.} Three leak vectors in the blind
  campaign (Appendix~\ref{app:leaks}); eight campaign records existed only under
  \texttt{/tmp}; CI failures were diagnosed from the run title for two days. Fixes:
  forensic leak checks, archive-then-clean, and reading the job log.
\end{itemize}

\subsection{Limits}

One author directs the agents; the maintainers' decisions are one reader per
repository. There are nine paired items and a seven-topic pilot with
one non-randomized assignment, and no randomised comparison of this
practice with a conventional one. The token costs and the pilot comparison
are descriptive (Section~\ref{sec:threats}). Roles
and prompts changed over the seven weeks of the record (2026-10-13 to 2026-12-02); the briefs of Appendix~\ref{app:prompts}
are those of the later items, and an earlier item may have run without
a given step. We make no claim that a different author, library or model
family would obtain the same yields.

\section{Threats to validity}\label{sec:threats}

\textbf{No estimate of the companion's effect.} The nine items have no
control arm, and the pilot control study (Section~\ref{sec:modes}) is too
small to estimate one and contains one non-randomized assignment, so the
comparison between companion overhead and the review effort of
conventional development is unmeasured --- the claim is bounded to what
Section~\ref{sec:costs} states.

\textbf{One maintainer per repository.} Every merge judgment reported here
is one maintainer's per library; ``the maintainer kept the results'' is one
expert reader's judgment, not a panel's.

\textbf{Companions cover only what the statement says.} The theorems are
statements over the reals: floating-point behaviour, early returns, input
validation and observer wiring are invisible to them, and nothing
mechanical links a Lean statement to the C++ --- the link is a human
reading (Section~\ref{sec:modes}, ``What a companion is and is not'').

\textbf{One library.} \ql{} is BSD-licensed, peer-reviewed, and unusually
transparent. The workflow transfers; the review dynamics and maintainer
interactions may not. The census-side threats (classification judgment,
selection effects, counterfactual reasoning) are the companion paper's
\cite{p1census}.

\section{Related work}\label{sec:related}

Property-based testing \cite{claessen2000} checks invariants against
random inputs; the obligation set behind this program differs in being
written as proof obligations at design time, and in including limit
obligations that random sampling cannot reach. The population-level
evidence for the obligation set --- which defects it would have caught,
at what bucket cost --- is the companion census paper's contribution
\cite{p1census}. The machine-checked
finance stack used here builds on Lean~\cite{lean2015} and
mathlib~\cite{mathlib2020}; the American-put convexity development and the
mathfin modules (Vasicek SDE, bootstrapping, It\^o calculus, and the
tempered-Asian moment theorems used in Section~\ref{sec:formal}) are prior
artifacts of this program. 
The census \cite{p1census} finds the defect species of \pr{2954} recurring: in
its sample of real-fix pull requests merged between 2026-09-07 and 2026-10-29,
consistency-limit and bound defects are a majority (a selection-enriched
sample, so not a population rate).

The Lean modules of Section~\ref{sec:formal} beyond the
Turnbull--Wakeman core reached \texttt{formal-mathfin} through PRs~\#325,
\#423, \#427 and \#428, and a related weak-uniqueness module through
PR~\#429; its maintainer has merged all five (the latter three together
in a combined backlog-wave merge, commit \texttt{906a984b}). In at least one
case the maintainer tightened the contribution using library context the
submission lacked: the Gy\"ongy~\cite{gyongy1986} mimicry bridge's flow-uniqueness hypothesis
(PR~\#429) was unified into one predicate, \texttt{IsWeakForwardFlow}, with a
new theorem, \texttt{gyongy\_mimicry\_const}, discharging it in the
constant-coefficient case via the submission's own
\texttt{weakForwardUniqueConst} --- in the maintainer's words, ``the bridge
is a proved theorem rather than a hypothesis.''

PR~\#325's barrier transcriptions
show the same dynamic completing a reduction the submission had carried
only halfway into the library's vocabulary. The review response proved
that the binary-barrier in--out parity's vanilla leg is a price: at the
risk-neutral drift $\mu = (r - \sigma^2/2)/\sigma^2$ the parity's vanilla
exponent is Black--Scholes' $d_2$ (\texttt{bboB1\_eq\_Phi\_bsd2}), so
knock-in $+$ knock-out $= e^{-rT}\Phi(d_2)$ --- the price
\texttt{bs\_cash\_or\_nothing\_formula} already proves. The maintainer's
merge-cleanup commit (\texttt{283e04ce}, pushed to the PR branch before
merge, via the allow-edits-by-maintainers mechanism) replaced the
submission's restating price theorem with the same fact as a statement
about the library's own pricing objects: \texttt{value\_digitalCall\_eq\_%
bboB1}, the value of the contract \texttt{Contracts.digitalCall} under the
Black--Scholes model, $V_{\mathrm{digitalCall}} = e^{-rT}\cdot B_1$ ---
routed through the contracts tower's
\texttt{Contracts.\allowbreak BlackScholes.\allowbreak value\_digitalCall} rather than left as a
bare arithmetic restatement of the discounted digital price. The same
commit extended the reuse pass the review had started
(\texttt{ptE1}/\texttt{ptE2} became \texttt{bsd1}/\texttt{bsd2} against
the barrier, mirroring the submission's \texttt{ptD1}/\texttt{ptD2}
change) and factored the down-and-out closed form that two theorems had
each spelled out --- the in--out collapse \texttt{ptCA\_down\_add\_up} and
the whole-life reduction \texttt{ptCA\_down\_monitored\_full\_life} ---
into one named definition, \texttt{ptDownOutCall} (the commit's own words:
``one name for the down-and-out form''). Neither the submission nor its
review response had used the contracts-tower route; that is the mechanism
in miniature --- the reduction is what a reviewer with full-library
context can complete, because the honest statement of what was proved
(the parity's vanilla leg is a price) is exactly what survives the
re-expression.

This bears on a different
question than the census paper's \cite{p1census} --- not whether
specification properties catch \ql{} defects, but whether the formal
artifacts this program produces are maintainable library content rather
than isolated proof scripts, which a domain expert who did not write them
found worth keeping and improving. A sixth module, the continuous-lookback
transcription of Section~\ref{sec:lookback-formal}, was submitted afterward
as PR~\#433 and merged on 2026-11-12.

Across the whole program, 92 of the 97 pull requests we filed at
\texttt{formal-mathfin} are merged as of 2026-12-05 (one is open, filed on 2026-12-04 and
outside this paper's item set; four were closed unmerged). Its release v2.1.0 of 2026-11-29 carries the 67 merged
by 2026-12-01; the 25 merged on 2026-12-02 and 2026-12-04 (eleven and fourteen) are not in a release.

\section{Conclusion}

Nine paired items ran end to end, eight with a machine-checked companion,
and none was documented as proof-driven --- which is the point of the
name. What the companions bought, in every case that produced a finding
of substance, was \emph{disclosure}: the midpoint-vs-intrinsic convention
the Asian ansatz hid; the exercise-boundary smoothness the American
engine silently depends on, a hypothesis its C++ cannot state; the
junk values named instead of priced at division-by-zero corners; the
modelling assumptions carried as hypotheses rather than absorbed into
code. The maintainer's reshapes on merge (the Heston terminal-value
instance, the Gaussian-moments consolidation, the expectation-vs-contract
restatement) are the complement of the same fact: the maintainer, one
reader with full library context, merged the first five companion pull
requests, removed two of their module files outright and reworked others in
the library's own terms: of the 47 declarations filed in them, 29 stand as
filed in the release, 3 were relocated, 1 restated and 14 dropped (Section~\ref{sec:modes}). The workflow --- derive the limit, write the guard from it, make
the regression test assert it (Section~\ref{sec:r2}) --- is shown here on
one library and one proof library, and its transfer is untested; the costs
are measured and bounded (Section~\ref{sec:costs}): an order of
magnitude of output-token spread, mutation harnesses catching test gaps,
and the localization power of the loop surviving a
capability reduction in the model seat.

The census companion paper
\cite{p1census} prices the slice this addresses at 4.0\% of real
defects; within that slice, the practice here is the argument that
machine-checked companions are maintainable library content, not
isolated proof scripts: every Lean module of Section~\ref{sec:formal}
except the Turnbull--Wakeman core merged upstream, as did 92 of our 97
pull requests to \texttt{formal-mathfin} in all, as of 2026-12-05 (one is open and four were
closed unmerged), several reshaped by the maintainer
into the library's own vocabulary.

\subsection*{Reproducibility}

Lean modules: \texttt{formal-mathfin} release v2.1.0 (2026-11-29), at the
paths given in the text, and the fork branch \texttt{fmgd-b1-tempered} at
commit \texttt{c3ac33aa} for the Turnbull--Wakeman core. \ql{} clone pins
\texttt{8d98cbd3c} and \texttt{70f240f29}; wheel 1.44 (Python~3.14). The
workspace memos cited by file name in the text (with model attributions
where they were recorded), the campaign
ledgers, the dispatch prompts and a manifest of every cited theorem with
its file are collected in an artifact archive with checksums. The artifact accompanying this paper is archived at Zenodo (DOI \artifactdoi) under CC BY-NC 4.0 for the written material, with the QuantLib snapshots under BSD-3-Clause and the Lean file under Apache-2.0 as the licence note in the archive states; the repository \ArtifactURL{} holds a README that points to the archive. The census data and harvest scripts are the companion
paper's artifacts \cite{p1census}.

\subsection*{Acknowledgements}

AI assistance: GLM models (Z.ai), run through the ZCode agent runtime, ran
the post-hoc justification campaign, the blind-discovery arms and the early
Lean builds; Claude models (Anthropic), run through Claude Code, built
the paired items and the pilot study. Both assisted with code and with the audit work,
and Claude assisted with drafting this paper. The author takes responsibility
for the content; following arXiv policy, no AI tool is listed as an author.

\appendix

\section{Dispatch-leak taxonomy and remediation}\label{app:leaks}

The blinded campaign's central risk was not that the audited agents would
reason poorly but that the dispatch harness would hand them the answer.
Three leak vectors were found, forensically documented, and remediated in
sequence; we record the taxonomy here because each vector was discovered
only by reading an agent's full transcript against its prompt, and because
none of the three is specific to this campaign --- any blinded-agent
experiment run through a session-based harness inherits the same exposure.

\textbf{V1: environment auto-injection.} Subagents dispatched through the
orchestrating session's own Agent tool receive, before their first tool
call, the orchestrator's session-context block --- including the git status
of the orchestrating repository. In the campaign's first pilot this block
contained the untracked filename of the campaign's own handoff document and
the sample-structure commit messages. Transcript forensics (one auditing agent
per cell, reading the full raw JSONL against the prompt, extracting every
tool call) found that no audited agent acted on the leaked content --- all
reads and writes stayed in scope, and no verdict traces to anything outside
the snapshot --- but exposure alone disqualified the mechanism: all eight
first-round cells were discarded, the in-session dispatch path was
abandoned, and the round was re-run under a session daemon rooted outside
any repository. Impact on the recorded sample: zero (the round was redone);
impact on cost: one full pilot round.

\textbf{V2: directory-tree instruction walk.} Sessions rooted under the
workspace parent still collected the workspace-wide instruction file via
the harness's ancestor walk --- 40 KB of context describing an unrelated
formalization program, real PR numbers included. Per-cell forensics again
found no action (one documented check traced both mentions of the
workspace's name to generic wording instructions and verified they
carry no information bearing on the audited snapshot), but the exposure
was structural, so the entire snapshot tree was relocated to a directory
with no instruction file at any ancestor and no repository overhead ---
the mechanism every later wave inherited. Snapshot directory names were
neutralized at the same time: the original paths embedded the pair's
role labels (\texttt{pos-}/\texttt{decoy-}), leaking the answer in the
working directory's name.

\textbf{V3: cross-session bookkeeping growth.} The session daemon's own
status block lists linked sessions by name; as waves dispatched dozens of
\texttt{snap-*arm-*} sessions, the roster grew to the point of disclosing
the experiment's meta-structure to every new dispatch. Unlike V1/V2 this
vector is probabilistic (roster size at spawn time, not the mechanism
itself), which is why the blindness guarantee is reported per wave rather
than uniformly (Section~\ref{sec:discovery}).

\textbf{Impact accounting.} Exposed pilot cells were disqualified, and the
fix-generation arm is the one arm recorded as re-run under the sanitized mechanism
(Section~\ref{sec:discovery}). The bookkeeping exposure of V3 was found only after
wave~2: four of the six inspected wave-2 and variant cells were disqualified under
the pilot's own standard and were not re-derived, and later waves are
prompt-hardened but not spot-check-complete. The recorded hit rates and
false-positive counts therefore describe clean-mechanism output for the pilot and wave~1
only, and carry that per-wave qualification afterwards. The costs that did land are three
mechanism migrations, one discarded pilot round, and the per-cell
transcript-forensics overhead that the action-based leak-check standard
requires. The primary artifacts --- the compromised-era reports, the
pre-hardening prompts, the per-cell leak-check transcripts, and the
retired-decoy contamination record (an orchestrator-prior-knowledge vector:
a decoy selected from a file the orchestrator independently knew to be
defective, whose ``false positives'' were real discoveries mislabeled by
the sampling error) --- are archived with the campaign data as
\texttt{ql-blind-v2-pilot-archive/}.

\section{Representative prompts}\label{app:prompts}

Texts as sent or as stored, with line breaks added for the column width, home-directory paths shortened to \texttt{\textasciitilde} and non-ASCII symbols transliterated; nothing else is changed. Section~\ref{sec:method} says which prompts exist only as descriptions. The artifact (\texttt{prompts/method/}) has the full set.

\subsection*{B.1 Builder brief, common part (pilot topics; verbatim except that the source's robot emoji is printed as ``?'', ``gate memo'' is printed ``run memo'' and omitted passages are marked [...], \texttt{control-study-build-common.md})}
\begin{Verbatim}[fontsize=\scriptsize,breaklines=true,breakanywhere=true,breakanywheresymbolpre={},breaksymbolleft={},breaksymbolright={},frame=leftline,framesep=2mm]
# Control-study BUILD stage: common brief (2026-11-26)

Applies to the three topics GJR-GARCH (arm A), compound option (arm B), Hull-White convexity (arm A). Each topic's own file (`control-study-build-<topic>.md`
in this folder) gives the change, branch and memo names. Follow the Topic 8 (CIR, fork #14) pattern: `memos/qlib-cir-smallsigma.md`.
Do NOT file anything upstream.

## Read first
`~/devv/study/study-mathlib/AGENTS.md` (rules 9, 13, 14, 16, 17, 22 and 24 incl. 24.1-24.6 [...]; 25 for the Lean arm),
`paper_quant_dev/HANDOFF-NEXT-[...]-2026-11-23.md` (sections 3-5), `memos/companion-control-study-protocol.md`, your topic's run log
`memos/companion-control-study-<topic>.md` (the arm and the spec defaults are written there; do not re-flip), your E-pass memo `memos/qlib-<topic>-epass.md`,
and `git -C ~/devv/qfin/QuantLib show origin/master:AGENTS.md` (sections 3.1-3.8, 5.2, 6 [...]).

## Stages (in order; checkpoint to your run memo `memos/qlib-<topic>-run.md` after each)
Commit ONLY your memo files in study-mathlib by explicit path (`git add <paths>`, never `git add -A`; trailer
`Co-Authored-By: Claude Sonnet 5.5 <noreply@anthropic.com>`; other sessions commit there concurrently, so retry a locked index).
1. **SPEC** into the run memo: the exact change, tests, oracles, mutation targets.
2. **BUILD** in a scratch worktree (`git -C ~/devv/qfin/QuantLib worktree add /tmp/ql-<topic> -b <branch> origin/master`). Configure
   `cmake -G Ninja -DCMAKE_BUILD_TYPE=Release -DCMAKE_CXX_COMPILER=/usr/lib64/ccache/c++ -DBoost_INCLUDE_DIR=/var/home/linuxbrew/.linuxbrew/include
   -DQL_BUILD_EXAMPLES=OFF -DQL_BUILD_TEST_SUITE=ON -DQL_BUILD_BENCHMARK=OFF`, then `ninja -j12 ql_test_suite` in the background with an explicit exit-code file
   (`cmd > log 2>&1; echo BUILD_EXIT=$? >> log`; a piped `| tail` MASKS ninja failures, learned in an earlier run). At most ONE build of yours at a time.
   Conventions (upstream AGENTS): AAD rules 3.5 (trailing `-> Real` on expression lambdas, `std::max<Real>`, Real-typed `?:`, no `constexpr Real`), added lines <= 100
   columns, `BOOST_TEST_MESSAGE("Testing X...")`, `QL_CHECK_CLOSE`/`QL_CHECK_SMALL`, no `SavedSettings`, comments time-independent (never narrate the fix's history), edge-case
   blocks of more than a few lines in a named helper, early returns keep auxiliary state consistent.
3. **PRE-FLIGHT**: mutation-test EVERY new assertion first (break the engine several ways, confirm each makes a test fail, record survivors, fix sensitivity).
4. [...]
5. **FILING BRANCH**: a squashed branch `<branch>-squashed` on current origin/master, patch-id identical to the built branch (`git patch-id --stable`), rebuild, rerun the topic's tests and
   the FULL suite on it. Push the built and squashed branches to the `fork` remote ONLY and open the fork preview PR on <fork-owner>/QuantLib (rule 24.1; never lballabio).
6. **PARK**: the QuantLib PR body `memos/qlib-pr-body-<topic>.md` (the defect and its measured size, the fix, the tests, disclosures; no internal tags like FNxxxx; no history-narrating
   wording; ends with `? Co-worked with [Claude Code](https://claude.com/claude-code)`).
**STOP after the last stage. Do NOT run the integration build and do NOT push `integration-quantlib`**: the coordinator runs it serially for all three topics (three
sessions racing on one branch would break it). Report: final heads, [...] mutation survivors, rough token cost per
session, your own errors found before filing, and anything you could not verify.

## Outcome measures (protocol, fixed beforehand)
[...] rough token cost per session; wall-clock; own errors found before filing;
for the arm-B topic, engine and Lean costs separately.

## Constraints
Never comment on, create or edit anything on github.com/lballabio or formal-applied-math (no PRs, issues, comments); pushes only to `fork` remotes (<fork-owner>/*), never `origin`;
additive commits only, no force pushes; the user's weekly usage is limited, so keep runs lean and checkpoint often; on a usage limit leave the exact resume point in the run memo;
if a premise fails or a medium-or-worse question needs the user, stop and report it plainly. The coordinator is the "Mathlib quantitative development handoff" session.
\end{Verbatim}

\subsection*{B.2 Lean companion paragraph of a topic brief (verbatim except that omitted passages are marked [...]; tail of \texttt{control-study-build-compound.md})}
\begin{Verbatim}[fontsize=\scriptsize,breaklines=true,breakanywhere=true,breakanywheresymbolpre={},breaksymbolleft={},breaksymbolright={},frame=leftline,framesep=2mm]
**Lean companion (arm B):** a formal-mathfin module proving the compound-option reduction with its headline: the time-dependent correlation rho = sqrt(V(Tm)/V(Td)) of the nested-horizon
Gaussian drivers and the no-root bound (mother strike above the daughter's maximum value: call 0, put its closed form). Without those it is only an identity on a transcribed closed form
(rule 14: label `reduced_core`, name the not-derived steps in the description field, hypotheses stated as hypotheses). BEFORE any lemma grep the WHOLE `MathFin/` tree (rule 16: the bivariate
normal CDF module and three sibling Black-Scholes modules exist; no compound/Geske module). Match the source's printed form (rule 17). Branch off origin/main in a worktree such as
`~/devv/study/mathfin-compound` (run `git -C ~/devv/study/study-mathlib/mathfin fetch origin` first; the local main may be behind); <author> header convention; no internal tags upstream
(rule 13); commit subjects never carry a bare #NN. [...] the hosted ledger sweep and build for the
corpus/ledger gates. Push to the `fork` remote of the mathfin repo ONLY; do NOT open the upstream PR (rule 25; the user decides).
**Engine stages 1-6 as in the common brief; Lean as an extra stage between the engine stages and the filing branch; extra parked file `memos/qlib-compound-lean-notes.md`.** Cite the merged
mathfin PR in the QuantLib body only once it exists; otherwise describe the Lean module as pending. Record engine and Lean token costs SEPARATELY (this is the with-Lean datum).
\end{Verbatim}

\subsection*{B.3 Spec-first rule (verbatim, workspace rule 26)}
\begin{Verbatim}[fontsize=\scriptsize,breaklines=true,breakanywhere=true,breakanywheresymbolpre={},breaksymbolleft={},breaksymbolright={},frame=leftline,framesep=2mm]
26. **Spec-first ratchet for proof-companion pairs (local workflow rule, 2026-11-25).**
    For every future proof-companion pair (QuantLib fix + Lean companion), the executable
    property check -- the MC/probe script or the regression test asserting the specification-level
    property -- is authored BEFORE the C++ fix and demonstrated failing on the pre-fix head with
    the predicted wrong values. Precedent already in the record: NS "test fails pre-fix with the
    predicted values" (ledger:L123, NS:L26-28). The pair memo records the actual order of work
    (fix-first / audit-first / spec-first) so the retro table (`memos/retro-score-defects-per-gate.md`
    Table A) stops reporting "nr". Exception: a live blind-hunt find where the fix was discovered
    before any property was written still lands its property check before the PR is opened, and
    the memo states the true order honestly. Rationale: Verus's sub-second feedback loop means
    the property is known at write time, not audit time (memo
    `paper_quant_dev/memos/verus-methodology-transfer.md` item 3); the ratchet converts the
    paper's "catches defects at design time" claim from a census argument into a per-pair
    process receipt.
\end{Verbatim}

\bibliographystyle{plainnat}
\bibliography{references}

\end{document}